\documentclass[
	aip,
	reprint,
	groupedaddress]{revtex4-2}
\usepackage{xparse}
\usepackage{physics}
\usepackage{bm}
\usepackage{hyperref}
\usepackage{siunitx}
\usepackage{graphicx}
\usepackage[version=4]{mhchem}
\graphicspath{{./}{./images/}}
\usepackage[dvipsnames]{xcolor}
\usepackage{comment}
\usepackage{subcaption}

\newcommand{\iu}{\ensuremath{\mathrm{i}}}        % imaginary unit
\newcommand{\kB}{\ensuremath{k_\mathrm{B}}}      % Boltzmann constant
\NewDocumentCommand{\eu}{ !o }{ 
	\IfNoValueTF{#1}
		{\ensuremath{\mathrm{e}}}
		{\ensuremath{\mathrm{e}^{#1}}}
}
\newcommand{\at}[2][]{#1|_{#2}}
\DeclareSIUnit\hartree{\ensuremath{\mathit{E}}_h}
\DeclareSIUnit\angstrom{\ensuremath{\mathrm{\AA}}}
\DeclareSIUnit\wn{\ensuremath{\mathrm{cm}^{-1}}}
\DeclareSIUnit\au{a.u.}
\DeclareSIUnit\atom{atom}
\newcommand{\eqn}[1]{Eq.~\eqref{eq:#1}}
\newcommand{\eqs}[2]{Eqs.~\eqref{eq:#1} and \eqref{eq:#2}}
\newcommand{\eqt}[2]{Eqs.~\eqref{eq:#1}--\eqref{eq:#2}}
\newcommand{\refx}[1]{Ref.~\citenum{#1}}
\newcommand{\fig}[1]{Fig.~\ref{fig:#1}}

\usepackage{xr} % or \usepackage{xr}
\newcommand{\figSI}[1]{Fig.~\ref{SI-fig:#1}}
\newcommand{\FigSI}[1]{Figure~\ref{SI-fig:#1}}
\newcommand{\tabSI}[1]{Tab.~\ref{SI-tab:#1}}

\begin{document}

\title{The Signatures of Nuclear Motion in Electronic Excited State Dynamics of Water Complexes}

\author{Hannah Bertschi}
\email{hannah.bertschi@mpsd.mpg.de}
\affiliation{MPI for the Structure and Dynamics of Matter, Luruper Chaussee 149, 22761 Hamburg, Germany}

\author{Connor L. Box}
\affiliation{Yusuf Hamied Department of Chemistry, University of Cambridge, Cambridge, UK}

\author{George Trenins}
\affiliation{MPI for the Structure and Dynamics of Matter, Luruper Chaussee 149, 22761 Hamburg, Germany}

\author{Mariana Rossi}
\email{mariana.rossi@mpsd.mpg.de}
\affiliation{MPI for the Structure and Dynamics of Matter, Luruper Chaussee 149, 22761 Hamburg, Germany}
\affiliation{Yusuf Hamied Department of Chemistry, University of Cambridge, Cambridge, UK}
\date{\today}

\begin{abstract}

We investigate light-induced charge transfer in a phenanthrene/water dimer complex using real-time time-dependent density functional theory (RT-TDDFT) coupled to multitrajectory Ehrenfest (MTEF) dynamics. The complex exhibits substantial large-amplitude nuclear motion that needs to be captured in the sampling of nuclear positions and momenta. We first benchmark sampling approaches for the isolated water dimer against path-integral methods, demonstrating that both anharmonic and quantum nuclear effects are essential for an accurate description of vibronic spectra. We find that quantum thermostat (QT) molecular dynamics offers an accurate and efficient description of these effects, whereas harmonic sampling leads to spurious low-energy spectral features. Our simulations on the phenanthrene/water dimer complex show that nuclear motion enables a reversal of the charge transfer after photoexcitation. By analysing the molecular-orbital populations and localization, as well as nonadiabatic coupling along selected trajectories, we establish that the hydrogen motion in one water molecule can have a decisive contribution to the charge-transfer reversal. We further establish that both adiabatic and nonadiabatic channels contribute to this process. Our results offer a deeper understanding of the nuclear motion mechanisms impacting charge transfer at water-carbon interfaces.
\end{abstract}

\maketitle

\section{Introduction%
\label{sec:introduction}}

Molecular interactions at water--carbon interfaces are important across diverse areas of science and technology, appearing in processes that range from atmospheric chemistry and environmental remediation to electrochemical energy conversion, catalysis, and molecular transport in porous materials. In particular, the presence of water can change certain properties of the carbon-rich substrate. For example,  energy transfer from photoexcited graphene electrons to water, leading to a faster cooling of graphene electrons, was recently observed experimentally~\cite{electron-cooling}. Water dynamics, particularly of the libration modes, was suggested as a key mediator of the energy transfer. These findings highlight that the nuclear degrees of freedom of interfacial water can actively participate in the dissipation and redistribution of electronic excitation energy. However, disentangling the underlying mechanisms remains a formidable challenge, owing to the high computational cost of simulating the coupled electronic--nuclear dynamics at extended interfaces. A pragmatic approach, therefore, is to first investigate simpler molecular systems for which simulating the fundamental interactions between water and carbon allows for a more in-depth study of different possible mechanisms at a reasonable computational cost.

Polycyclic aromatic hydrocarbons (PAHs) are especially well suited to this purpose. PAHs are a major carbon-containing species found throughout the interstellar medium, where they are exposed to ultraviolet (UV) radiation~\cite{tielensInterstellarPolycyclic2008}. PAHs are expected to interact with water both in water-rich ice environments and in small PAH--water complexes containing only a few water molecules~\cite{bouwmanPhotochemistryPAH2010, nobleEfficientPhotochemistry2017}. Interactions with water substantially alter the response of PAHs upon UV excitation, affecting both their ionization and subsequent chemical reactivity~\cite{nobleEfficientPhotochemistry2017, bouwmanPhotochemistryPAH2010, cookPHOTOCHEMISTRYPOLYCYCLIC2015, bouwmanPhotochemistryPolycyclic2011}. In particular, it is known that the availability of water electronic states opens new charge-transfer excitation pathways for PAHs~\cite{excited-states-PAHs,PAHs-photoproducts}. A reaction mechanism via such a state has been postulated for irradiated coronene/water complexes~\cite{nobleEfficientPhotochemistry2017}.

Real-time insight into such charge-transfer dynamics can be derived from first-principles simulations, but to describe these processes accurately we need to account for several important factors. Firstly, molecules are quantum systems. The zero-point delocalization (and, more generally, the thermal quantum statistics) of their constituent atoms, in particular hydrogens, should be included in the simulations.
Secondly, upon UV irradiation a molecule is promoted to a non-stationary excited electronic state, and simulations should describe its evolution in time.
Lastly, the nuclear dynamics responds to the time-dependent changes in the electronic state. When nuclear motion occurs on timescales that are comparable to the electronic dynamics, this coupling can significantly influence charge redistribution and should also be accounted for.

In a semi-classical picture, the realization of photoexcited dynamics starts by selecting the initial conditions (ICs), consisting of the nuclear positions and momenta and the corresponding electronic ground state~\cite{IC_nonadiabatic, gs_photolysis, cvjetinovicInitialConditions2026a, laser-induced, vibronic_spectra, livelyRevealingUltrafast2024, yuChargeTransfer2022, perrellaUnderstandingCharge2023, NQE_mtef}. A popular strategy for assigning ICs is to sample a set of initial nuclear conditions from the Wigner function~\cite{Wigner_function}, which describes a quantum quasiprobability distribution in phase-space.
In general, it is not feasible to sample the exact Wigner function of a molecular system. A common workaround is to sample the distribution of a local harmonic approximation to the underlying potential energy surface (PES)~\cite{IC_nonadiabatic, gs_photolysis, cvjetinovicInitialConditions2026a, laser-induced, vibronic_spectra, livelyRevealingUltrafast2024}. However, molecular and condensed phase systems that exhibit large-amplitude curvilinear motion, frequently encountered in liquids and non-covalently bonded complexes, are not well described by such an approximation. 

Nuclear quantum effects (NQEs) in such anharmonic systems are better described by other types of approximations. Examples include specialized thermostats, such as the quantum thermostat~\cite{NQE-thermostat, colored-noise} (QT) and the quantum thermal bath~\cite{dammakQuantumThermal2009}, which are based on generalized Langevin equations (GLEs). They enforce the correct quantum energy distribution in the harmonic limit, and approach the anharmonic classical limit at high temperatures. These techniques have performed well for both gas- and condensed-phase systems, incurring a computational cost comparable to standard Langevin dynamics~\cite{huppertSimulationNuclear2022a}. There are also approaches that further improve on the harmonic approximation~\cite{cvjetinovicInitialConditions2026a} or GLE thermostats~\cite{pleSamplingThermal2019}, but they come at a much higher computational cost.

After photoexcitation, it is important to consider the dynamical coupling of the nuclear motion with the electronic dynamics.
Although a fully quantum-mechanical treatment of nonadiabatic electron--nuclear dynamics is computationally prohibitive for realistic systems, semi-classical approximations have given rise to a wide variety of computationally feasible trajectory-based methods~\cite{crespo-oteroRecentAdvances2018, Gao.Geva.2020}. 
Of these methods, multitrajectory Ehrenfest dynamics (MTEF) is especially well suited to our problem. On the one hand, it can be combined with real-time time-dependent density functional theory (RT-TDDFT) to propagate the field-driven electronic dynamics without explicit calculation of excited state electronic surfaces. On the other hand, its derivation from the quantum--classical Liouville equation prescribes that ICs be drawn from the Wigner distribution~\cite{QCLE, AlmostClassical}, which rigorously incorporates quantum nuclear thermal statistics into the framework.

These ingredients (quantum, anharmonic initial conditions and coupled electron--nuclear dynamics under an explicit field) have rarely been combined to study charge transfer in water--carbon interfaces. Excited states are typically computed for only a few equilibrium geometries~\cite{PAHs-photoproducts, excited-states-PAHs, queirozPhotoabsorptionMicrohydrated2023}. Real-time studies typically keep the nuclei fixed during the electronic dynamics~\cite{chapmanUltrafastCoherent2011, perrellaUnderstandingCharge2023} or omit an explicit coupling to the exciting field~\cite{perrellaUnderstandingCharge2023, chapmanUltrafastCoherent2011, yuChargeTransfer2022, andrearozziQuantumCoherence2013, guerriniVibronicDynamics2023}. For water bound to an aromatic surface, these simplifications are particularly questionable. The water molecules are only held by weak hydrogen bonds and dispersion interactions; they undergo large-amplitude, strongly anharmonic motion even at low temperatures, and their hydrogen atoms carry substantial zero-point energy. Furthermore, the light hydrogen nuclei move appreciably on the femtosecond timescale of the charge redistribution, pointing to the importance of electronically nonadiabatic effects.

In this paper, we investigate how quantum nuclear fluctuations and anharmonicities in the initial nuclear coordinate distribution reshape the excited state response relative to equilibrium initial conditions, and whether nuclear dynamics can qualitatively alter the outcome of charge transfer. We analyse the importance of  both effects for the water dimer on phenanthrene, a spectroscopically characterized complex that serves as a minimal molecular model of a water--carbon interface~\cite{phen-water-clusters, tunneling_phenanthrene}. We combine QT sampling of the thermal Wigner distribution, made efficient with machine-learning interatomic potentials (MLIPs), with RT-TDDFT and MTEF, driving the complex with an explicit laser pulse.
Our benchmarks for the isolated water dimer confirm that QT sampling closely approximates the exact quantum thermal distribution where the harmonic approximation fails. Our MTEF simulations using ICs generated by QT sampling show that nuclear motion in the phenanthrene complex changes the course of the charge transfer from phenanthrene to water triggered by a \SI{5}{\electronvolt} pulse. In the long-time limit, phenanthrene acquires excess electronic density, in contrast to the simulations with clamped nuclei, where the phenanthrene charge returns to its equilibrium value. We identify at least two channels, one adiabatic and one nonadiabatic, that contribute to this charge back-transfer. The motion of the hydrogen atoms in the water dimer proves to be of central importance, and the use of an ensemble of molecular trajectories, as opposed to single-trajectory Ehrenfest dynamics, is essential for capturing this behaviour.

The rest of this article is structured as follows: In Sec.~\ref{sec:Methodology} we set out the workflow and the methodology used to propagate electrons and nuclei, as well as to initialize the nuclear configurations, providing the relevant computational details of our simulations. Section~\ref{sec:results} presents the results of our numerical simulations, with Sec.~\ref{sec:water-dimer} focussing on benchmark calculations for the water dimer and Sec.~\ref{sec:dimer-phen} analysing charge transfer in the phenanthrene/water dimer complex. Section~\ref{sec:conclusions} concludes the article.

\section{Methodology
\label{sec:Methodology}}

In the following, we summarize the workflow we followed to obtain the results discussed in Section~\ref{sec:results} and specify overarching technical details of the simulations. A deeper explanation about the different methods and corresponding key equations are given in the Appendix.

\subsection{Simulation workflow%
\label{sec:workflow}}

\begin{figure*}[ht]
    \centering
    \includegraphics{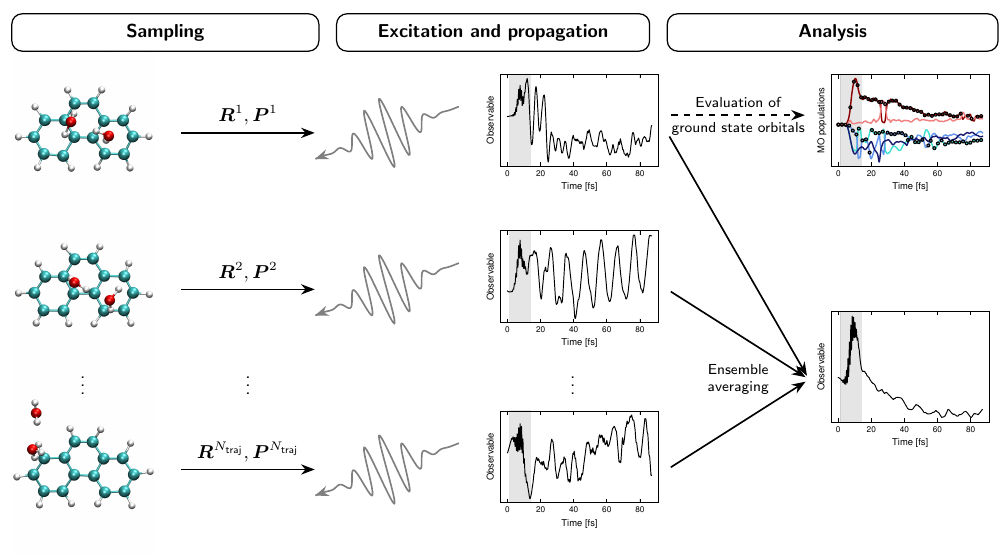}
    \caption{Schematic of the simulation workflow: (i)~sampling of the initial nuclear conditions on the ground state potential energy surface with the quantum thermostat; (ii)~excitation from the ground state with an electric pulse and RT-TDDFT/Ehrenfest propagation of each trajectory; (iii)~ensemble averaging of observables such as the atomic charges or dipole moment and evaluation of the ground state orbitals along selected trajectories to compute MO populations, MO charges and nonadiabatic couplings.}
    \label{fig:workflow}
\end{figure*}

All simulations of photoexcited dynamics in this work follow a common workflow, sketched in \fig{workflow}. First, initial nuclear positions $\bm{R}$ and momenta $\bm{P}$ are sampled from an approximation to the thermal Wigner distribution, \eqn{Wigner}, which incorporates finite-temperature and  nuclear quantum effects (see Appendix~\ref{app:thermal-wigner}). Then, for each IC, the electronic ground state is computed, the system is excited by an external electric field, and the coupled electron--nuclear dynamics is propagated in real time with RT-TDDFT (see Appendix~\ref{app:RT-TDDFT}) and, when specified, Ehrenfest dynamics (see Appendix~\ref{app:MTEF}). Observables are computed as averages over the resulting ensemble of independent trajectories, i.e., within multitrajectory (see Appendix~\ref{app:MTEF}) or with single trajectory Ehrenfest dynamics (STEF). The charge-transfer dynamics is analysed in terms of molecular charges and molecular-orbital (MO) populations (see Appendix~\ref{app:nacs}). Each step is detailed below.

\subsection{Sampling of the nuclear initial conditions%
\label{sec:workflow-sampling}}

The nuclear sampling is done in i-PI\cite{ipi3}. In this work we explore harmonic sampling, classical sampling and sampling with the quantum thermostat (see Appendix~\ref{app:thermal-wigner}). Where possible, we benchmark results against path-integral molecular dynamics (PIMD) observables. For the quantum thermostat, we validate the choice of the parametrization by benchmarking it for benzene and the water dimer. The tests for benzene are described in Sec.~\ref{SI-sec:benzene} of the SI.

For the water dimer sampling benchmark, the forces and potential are obtained with the MBX potential~\cite{MBX}. For the generation of ICs for Ehrenfest dynamics we use density functional theory (DFT) in FHI-aims~\cite{blumInitioMolecular2009, blumRoadmapAdvancements2026} with the tight basis set and the PBE\cite{pbe} exchange-correlation functional. The harmonic sampling requires the normal-mode eigenvectors and eigenvalues. These are calculated in i-PI by diagonalizing the finite-differences dynamical matrix at the equilibrium geometry. The quantum thermostat dynamics is propagated with the parametrization labelled as $N_s=8$, $K(\omega) \sim 0.1\omega_\text{max}$ and $\hbar\omega/kT = 100$ on the GLE4MD website~\cite{gle4md} and is run for \SI{175}{\pico\second}. PIMD results converge at 64 beads and are run for \SI{60}{\pico\second}. PIMD simulations with an open path on either a hydrogen or an oxygen atom are run with 64 beads and for \SI{250}{\pico\second}. During the dynamics, the donor and acceptor molecules, as well as the hydrogen atom participating in the hydrogen bond, switch several times. The sampled ring-polymer configurations are selected such that the open-path atom spends an equal amount of time in the two/four atomic environments in the case of oxygen and hydrogen, respectively. All QT and PIMD simulations on the water dimer use a \SI{0.25}{\femto\second} time step.

We use the same QT parametrization ($N_s=8$, $K(\omega) \sim 0.1\omega_\text{max}$ and $\hbar\omega/kT = 100$) for the generation of the MTEF initial nuclear conditions for the water dimer on phenanthrene at \SI{120}{\kelvin}. For sampling water on phenanthrene, we trained a MACE\cite{mace} interatomic potential on DFT data obtained from FHI-aims with a tight basis set. The underlying RPBE\cite{hammerImprovedAdsorption1999} functional and D3 dispersion corrections\cite{d3-correction} were selected based on comparisons to DLPNO-CCSD(T) calculations in ORCA\cite{neeseSoftwareUpdate2025, riplingerEfficientLinear2013, riplingerNaturalTriple2013} for the same system with one rather than two water molecules\cite{tunneling_phenanthrene} (see SI, \ref{SI-sec:phenanthrene-functionals}), providing a higher-level benchmark for the electronic structure approximation. We benchmarked both the energies of minima (see \figSI{CC-benchmark}) and minima displaced \SI{1}{\angstrom} away from phenanthrene (see \figSI{CC-benchmark-far}). The energy differences between the relevant minima are only on the order of a few tens of \si{\milli\electronvolt}, making their precise ordering challenging to resolve.

To practically generate ICs, a MACE interatomic potential was trained on 1005 structures obtained from \textit{ab~initio} QT trajectories at \SI{120}{\kelvin} and on structures around the local minima identified in \refx{phen-water-clusters}. Due to the long timescales on which the water dimer moves across the phenanthrene unit, the ICs are sampled from quantum-thermostat trajectories at \SI{10}{\pico\second} intervals. 
In the following, we refer to this machine-learned interatomic potential as MLIP.

The reliability of the MLIP can be gauged by benchmarking. It achieves an MAE of \SI{1.5}{\milli\electronvolt\per\atom} for energies and \SI{19.5}{\milli\electronvolt\per\angstrom} for forces on a test set of 201 structures, which were randomly selected from the configurations compiled for training the MLIP. The potential remained stable in all four trajectories for the first \SI{0.65}{\nano\second} of simulation; at later times, unphysical events occurred in two of them, and the affected segments were discarded.
The MLIP reproduces all the phenanthrene/water dimer minima reported in \refx{phen-water-clusters}, although their energy ordering differs somewhat, as discussed in Sec.~\ref{SI-sec:SP-energies}. The MLIP fit introduces errors comparable in magnitude to the few tens of \si{\milli\electronvolt} energy difference between the conformers (see SI, \figSI{minima-SP}). These limitations are the subject of further considerations later in this paper.

\subsection{Excitation and real-time propagation%
\label{sec:workflow-propagation}}

For each IC, the ground-state DFT calculation at the sampled nuclear geometry provides the initial orbitals and density at $t=0$. The RT-TDDFT and Ehrenfest dynamics is run in FHI-aims~\cite{blumRoadmapAdvancements2026, hekeleAllelectronRealtime2021, xuLagrangianFormulation2024}. We use the same basis set, functionals and dispersion methods as for the generation of ICs. The RT-TDDFT simulations are propagated with a one-step predictor--corrector scheme~\cite{hekeleAllelectronRealtime2021, zhuSelfconsistentPredictor2018} using a first-order Crank-Nicolson propagator~\cite{ullrichTimedependentDensityfunctional2016, castroPropagatorsTimedependent2004}. The Kohn--Sham orbitals evolve according to \eqs{TDKSE}{KS-hamiltonian} within the adiabatic approximation for the exchange-correlation (XC) potential, and couple to the external field through \eqn{V-ext}. Unless they are held fixed, the nuclei evolve according to \eqn{nuclei-dynamics} on the mean-field potential generated by the instantaneous electronic density, and couple to the field through \eqn{V-ext-nuclear}. Each trajectory is propagated independently. As a reference, we also perform single-trajectory Ehrenfest dynamics initialized at the equilibrium geometry.

For the water dimer we simulate vibronic spectra with a delta-kick excitation, approximated in FHI-aims with
\begin{equation}\label{eq:delta-kick}
 \boldsymbol{E}(t) = \boldsymbol{E}_0 \exp \left(\frac{t - t_c}{w} \right) \left[ 1 +  \exp \left(\frac{t - t_c}{w} \right)\right]^{-2},
\end{equation}
using $t_c = 0$, $w =$ \SI{0.8}{\au}, $E_0 =$ \SI{0.04}{\au}. Further information on computing the vibronic spectra is detailed in Sec.~\ref{SI-sec:linear_spec} of the SI. The spectra are averaged over simulations with three orthogonal directions of the external field. The electrons are propagated with a time step of \SI{0.05}{\au} and a trajectory duration of 6000 and \SI{3500}{\au} for STEF and MTEF, respectively. The MTEF results are obtained by averaging over 200 trajectories.

The charge-transfer dynamics between a water dimer and phenanthrene is excited with a sinusoidal electric field damped by a Gaussian envelope
\begin{equation}
    \label{eq:e-field}
    \bm{E}(t) = \bm{E}_0 \exp[-\frac{(t-t_c)^2}{2 w^2}] \sin[\omega(t-t_c)].
\end{equation}
Here $E_0 =$ \SI{0.02}{\au}, and the electric field is polarized perpendicular to the plane of the phenanthrene molecule. The other parameters (all in atomic units) are $t_c = 320$, $w = 211.9$, and $\omega =0.1835$, which corresponds to an excitation energy of \SI{5}{\electronvolt} and a pulse duration (FWHM) of \SI{12}{\femto\second}. The 255 MTEF trajectories are each propagated for \SI{3600}{\au} using a time step of \SI{0.15}{\au} for both electrons and nuclei. Starting from the same ICs, we additionally carry out simulations with clamped nuclei, in which only the electrons are propagated with RT-TDDFT, to isolate the effect of nuclear motion on the charge-transfer dynamics.

\subsection{Analysis%
\label{sec:workflow-analysis}}

Ensemble-averaged observables are evaluated as averages over the MTEF trajectories according to \eqn{dipole-av}. Absorption spectra of the water dimer are obtained from the Fourier transform of the time-dependent total dipole moment after the delta-kick excitation, as given by Eqs.~\eqref{SI-eq:dipole} and~\eqref{SI-eq:linear-spec} of the SI.

To characterize the charge transfer between phenanthrene and a water dimer we compute the charges of both phenanthrene and the water dimer. This is done with Mulliken atomic charges~\cite{mullikenElectronicPopulation1955}, which define atomic electronic occupations by projecting the density onto the localized basis functions associated with an atom. A Mulliken analysis is also carried out for the orbitals, to establish on which part of the system they are localized. A MO is assigned to water if more than half of its density is associated with the water dimer, and otherwise to phenanthrene.

To identify the mechanism of charge transfer, we analyse in detail five trajectories in which the molecular charges evolve similarly to the ensemble average. For these, the instantaneous RT-TDDFT orbitals are projected onto the ground-state MOs at the same nuclear geometry, yielding the MO occupations of \eqn{occupation}. A change of MO localization at near-constant occupation indicates adiabatic charge transfer, whereas a change of occupation at near-constant localization indicates nonadiabatic charge transfer. For the latter, the contributions of individual nuclear coordinates and MOs to the occupation change are obtained from \eqn{occupation-evolution}, with the nonadiabatic couplings (NACs) evaluated through \eqs{nonadiabatic-coupling}{fhiaims-nacs}, and compared to the numerical time derivative of the occupations. As discussed in Appendix~\ref{app:nacs}, this NAC description is approximate and is expected to hold once the external field has vanished and the electronic density is not too significantly different to the ground-state one.

The orbital population analysis requires the electron-phonon coupling matrix elements $e_{ij}^m$ as input. We compute these in FHI-aims~\cite{boxInitioCalculation2023} for each combination of two orbitals $i$ and $j$ in a large range (typically around HOMO$-28$ to LUMO$+43$) considering all nuclear degrees of freedom $m$ of the water dimer. We use the numerical friction setting, which calculates the matrix elements by finite differences. Additionally, the calculations are carried out in the exact matrix elements mode. We plot the molecular charges, MO populations and their derivative after applying a Butterworth low-pass filter~\cite{butterworth1930theory, virtanenSciPy102020} with a frequency of \SI{3.5}{\electronvolt}, to remove high-frequency oscillations.

\section{Results%
\label{sec:results}}

To model the excited electronic dynamics of water in contact with carbon-based aromatic systems, the thermal Wigner distribution needs to be sampled accurately. Hence, we first benchmark the sampling and vibronic spectra on an isolated benzene molecule and an isolated water dimer. Since benzene and other aromatic molecules are quite rigid, strong anharmonic effects are not expected. We show in the SI a comparison of different quantum thermostat parametrizations [\tabSI{gle} and \figSI{benzene_Teff}] and that  harmonic sampling of nuclear distributions is a valid approximation [\figSI{benzene_dist}]. \FigSI{benzene_spectra} shows that the optical excitation spectra of benzene do not differ much from the ones obtained using anharmonic sampling. However, and more importantly, this benchmark also shows that if a quantum thermostat is used, its parametrization truly matters, especially for capturing the zero-point energy of the highest-frequency modes correctly [\figSI{benzene_Teff}]. For the water dimer in Sec.~\ref{sec:water-dimer}, we expect any harmonic sampling of nuclear distributions to fail more dramatically, as large-amplitude motion needs to be accounted for. We assess how well the quantum thermostat reproduces the reference quantum distributions. These benchmarks are discussed in detail below, before we move on in Sec.~\ref{sec:dimer-phen} to the application of the framework to charge-transfer excitations in the phenanthrene/water dimer complex.

\subsection{Benchmarking quantum thermostat sampling for the water dimer%
\label{sec:water-dimer}}

\begin{figure*}[t]
	\includegraphics{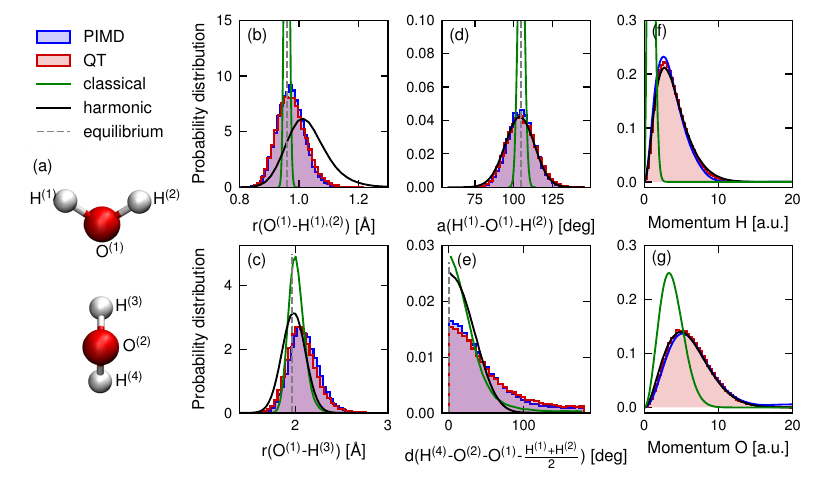}
	\caption{Distributions of the water dimer internal coordinates and momenta are shown sampled with different methods. Shown are the (a) water dimer geometry (b) \ce{O-H} bond length of the hydrogen acceptor molecule (c) length of hydrogen bond (d) bond angle of the acceptor molecule (e) dihedral angle (f) radial momentum distribution $p^2 \ n(p)$ averaged over all hydrogen nuclei and (g) oxygen nuclei. %
	\label{fig:dimer_dist}}
\end{figure*}

Due to internal rotations, the water dimer [\fig{dimer_dist}(a)] can be expected to show significant anharmonic effects. Additionally, at lower temperatures, NQEs will considerably impact the range of structures being explored. We benchmark the sampling of nuclear positions and momenta by quantum thermostat dynamics, classical molecular dynamics, and the quantum harmonic approximation against the exact quantum reference from PIMD. We then probe the consequences of these initial distributions on an excited state property of this molecular complex, namely its optical absorption spectrum.

Multiple distributions of internal coordinates are plotted in \fig{dimer_dist}(b--e). The temperature of \SI{60}{\kelvin} was chosen so that sampling is not too slow, but the dimer still does not dissociate during the dynamics. The QT parametrization is chosen based on a comparison to the PIMD reference of all three parameter sets applicable to the water dimer at \SI{60}{\kelvin}, which is shown in the SI \tabSI{gle-dimer} and \figSI{dimer-qt-pimd}. The resulting QT distributions in \fig{dimer_dist}(b--e) closely match the PIMD results. The classical distributions are centred around the correct value, but their spread is considerably underestimated due to the neglect of NQEs.

Other than for the H--O--H angles, internal-coordinate distributions computed by quantum harmonic sampling deviate substantially from the PIMD reference. This is predominantly because normal modes, by definition, only describe linear motion. However, the low-frequency normal modes of the water dimer are comprised of internal rotations and have pronounced curvilinear character. This is schematically shown in \figSI{dimer-HOMO-LUMO}(a) in the SI for the lowest-frequency normal mode (\SI{134.5}{\per\centi\meter}) describing the rotation of donor and acceptor water molecules in opposite directions about the intermolecular \ce{O\bond{~}O} axis.
Displacements along such  normal modes are tied to elongated \ce{O-H} bonds as compared to the equilibrium bond lengths [\figSI{dimer-HOMO-LUMO}(b)]. Consequently, the harmonic approximation artificially skews the nuclear distribution towards long \ce{O-H} bonds [\fig{dimer_dist}(b)]. The same effect is also responsible for the underestimation of the hydrogen-bond length [\fig{dimer_dist}(c)] and the reduced spread in the dihedral angle [\fig{dimer_dist}(e)]. The quantum thermostat does not suffer from any of these issues and is in good agreement with the PIMD reference even for this strongly anharmonic system. The breakdown of the harmonic approximation for such molecular motions has also been reported for other molecular systems, and quantum thermostats have been shown to be one of the effective alternatives that resolve this issue~\cite{gs_photolysis, IC_nonadiabatic, cvjetinovicInitialConditions2026a}.

To assess the impact of anharmonicity on the momenta, we analysed radial momentum distributions, benchmarked against the exact open-path PIMD\cite{open_path1} results. We closely follow the procedure in \refx{momentum_ipi} to obtain these distributions. Two PIMD simulations were carried out to produce the two momentum distributions in \fig{dimer_dist}(f--g): one with an open path on one of the oxygen atoms and another with an open path on one of the hydrogen atoms. Deviations from the reference PIMD distributions are small, but even so, the quantum thermostat improves upon the harmonic approximation. Classical sampling is unsuitable here as well; the resulting momenta are too small.

\begin{figure}[b]
	\includegraphics{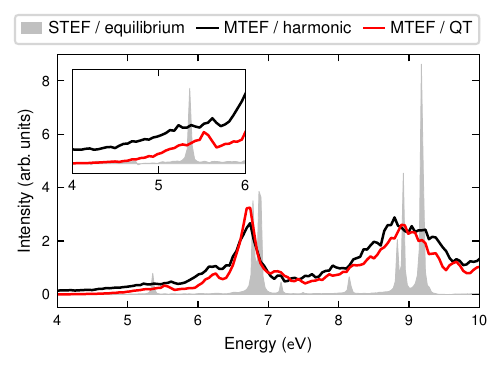}
	\caption{Absorption spectrum of the water dimer simulated at \SI{60}{\kelvin} using STEF with equilibrium ICs, as well as MTEF with harmonic and QT sampling. %
	\label{fig:dimer_spectra}}
\end{figure}

\begin{figure*}[t]
	\includegraphics{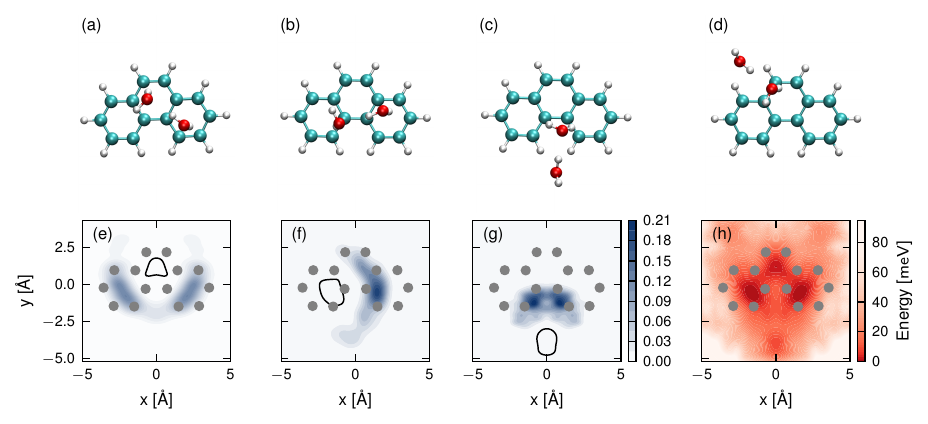}
	\caption{(a-d) Four representative local minima of the water dimer on phenanthrene that lie within a 25~meV range from the minimum. While their relative ordering differs between DFT and the MLIP (see SI, \tabSI{local-energy}), with the MLIP used in this work, structure (a) is the lowest energy structure. Panels (e) to (g) show conditional probabilities of one oxygen atom, given that the other one is constrained inside the black line. The free energy surface from the oxygen positions is in (h). %
	\label{fig:phen-wat}}
\end{figure*}

The vibronic optical absorption spectra in \fig{dimer_spectra} are simulated at the same temperature of \SI{60}{\kelvin} using STEF initialized from equilibrium and MTEF with both harmonic and QT initial nuclear conditions. We decided not to carry out MTEF with classical sampling, as it fails to capture the correct distribution for all the internal coordinates and momenta shown in \fig{dimer_dist}. The STEF spectrum shows well-defined peaks corresponding to electronic transitions at the equilibrium geometry. The finite width of the peaks is a result of the finite simulation time. Inclusion of temperature and nuclear quantum effects leads to a broadening of the peaks.

The choice of harmonic or quantum thermostat sampling impacts the spectra. Harmonic sampling has been found before to lead to wrong excited states properties for systems with large-amplitude motion~\cite{gs_photolysis, IC_nonadiabatic, cvjetinovicInitialConditions2026a}. The peaks in the quantum thermostat spectrum are sharper; as shown in the inset of \fig{dimer_spectra}, the intensity correctly decays to zero at low excitation energies for spectra computed using QT, but not harmonic, sampling. This happens because the harmonic approximation oversamples large \ce{O-H} bond lengths. As we show in \figSI{dimer-HOMO-LUMO} (c) and (d), the elongation of this bond reduces the HOMO--LUMO gap. This correlation and the erroneous sampling of the elongated bonds in the harmonic sampling give rise to the spurious low-energy signals in the spectrum.

\subsection{Charge transfer in the phenanthrene/water dimer complex%
\label{sec:dimer-phen}}

Having established the importance of a proper quantum, anharmonic and configurationally diverse sampling of ICs for mobile complexes like the water dimer, we move on to the study of the phenanthrene/water dimer complex.

The atoms in this complex (\fig{phen-wat}) undergo motion ranging from stiff, near-harmonic vibrations of the aromatic framework, to the highly anharmonic internal rotations and restricted translation of the water dimer. 
Our extensive benchmarking of QT parametrizations has identified the optimal settings for sampling the thermal quantum statistics in both the near-harmonic case (i.e. benzene in Sec.~\ref{SI-sec:benzene}) and in the anharmonic case, as detailed in the last section.

With the quantum thermostat we perform sampling at a temperature of \SI{120}{\kelvin}, which is low enough that none of the water molecules dissociate, while still translating across phenanthrene. The dynamics is driven by a MLIP (see Sec.~\ref{sec:Methodology}). The water dimer explores a wide range of adsorption sites on phenanthrene, with many local minima. Four of those are shown in \fig{phen-wat}(a-d). Their energies span a few tens of \si{\milli\electronvolt}, which is difficult to capture accurately as will be discussed later. The free energy of the explored configurations also spans a few tens of \si{\milli\electronvolt} [\fig{phen-wat} (h)]. A water molecule is preferentially adsorbed on top of an aromatic ring, but other configurations are also possible. Conditional probability distributions in \fig{phen-wat}(e)--(g) indicate that the two water molecules are always hydrogen-bonded, and at least one of them is located over phenanthrene.

\begin{figure}[ht]
    \centering
    \includegraphics{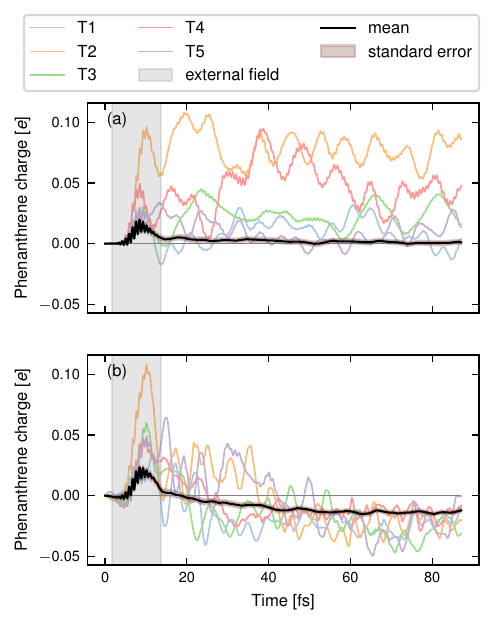}
    \caption{Change in the Mulliken charge of phenanthrene after a laser pulse with (a) clamped nuclei and (b) moving nuclei, initialized from sampling with a quantum thermostat at \SI{120}{\kelvin}. The mean from all 255 trajectories is shown, as well as five highlighted trajectories. The initial phenanthrene charge is subtracted before averaging. At the start of the propagation a \SI{5}{\electronvolt} pulse is applied to excite a charge transfer (FWHM of the pulse is shown as shaded region).}
    \label{fig:ct-mtef}
\end{figure}

We note that, as discussed in Sec.~\ref{sec:Methodology}, the MLIP cannot capture the precise energetic ordering of the minima of this complex. In the free-energy surface presented in \fig{phen-wat}(h), we note that the lowest free-energy minima do not correspond to the most stable conformer at extremely low temperatures identified in \refx{phen-water-clusters}. While we cannot rule out that this is due to the remaining inaccuracies of the MLIP, we note that these small static energy differences are expected to be strongly modulated by the quantum nuclear and finite-temperature effects included in our sampling, through zero-point and entropic contributions of comparable magnitude. Thus, we believe that the MLIP provides a sufficiently accurate representation of the relevant low-energy region of the PES for the subsequent quantum thermostat sampling.

The combination of the MLIP with a quantum thermostat allows us to efficiently initialize the atomic positions and momenta for the simulation of a charge-transfer excitation in real time. At the start of the simulations the complex is exposed to an electric pulse given by \eqn{e-field}. The frequency of the pulse corresponds to an excitation energy of \SI{5}{eV}, which approximately matches the energy gap between the phenanthrene-localized HOMO/HOMO$-$1 and the water-localized LUMO$+$3 (see SI, Table~\ref{SI-tab:trans-dipole}). This excitation promotes electronic charge transfer from phenanthrene to water.

We analyse the impact of nuclear dynamics on subsequent charge redistribution by performing two sets of calculations, both starting from the same ICs. In the first set, comprising 255 independent trajectories, the atoms are held fixed while the electronic dynamics are propagated with RT-TDDFT. In the second set, comprising the same number of trajectories, the atoms are allowed to move and an initial momentum is included in the ICs. The coupled nuclear--electronic motion is propagated according to Ehrenfest dynamics. Both calculations account for nuclear quantum thermal statistics but only the latter factors in nuclear dynamics. The results of these two sets of simulations are shown in \fig{ct-mtef} and represent the central result of this paper.

In both cases, on average some electronic density is transferred from phenanthrene onto the water dimer, before mostly reverting to phenanthrene by the end of the electric pulse. Phenanthrene accumulates a small excess positive charge at the end of excitation, as shown by the mean in \fig{ct-mtef}. Up to this point, our clamped- and mobile-nuclei simulations appear quite similar; however, their behaviours start to diverge once the external field is turned off. Whereas with clamped nuclei the charge on phenanthrene stays mostly constant, tending to its equilibrium value in the long-time limit [\fig{ct-mtef}(a)], for moving nuclei the simulations predict a puzzling reverse flow of electron density from water to phenanthrene [\fig{ct-mtef}(b)].

Importantly, this behaviour only becomes apparent when we average over the quantum thermal ensemble. Individual trajectories do not necessarily follow the averaged behaviour as shown in \figSI{all-charges}. In some cases the external field leads to an accumulation of electronic density on phenanthrene. This illustrates the potential pitfalls of single-trajectory approaches such as STEF.

To understand the dominant mechanism by which nuclear motion mediates charge transfer, we perform a detailed analysis of five trajectories for which the molecular charges show similar behaviour as the ensemble mean. These trajectories are labelled T1-T5 in Fig.~\ref{fig:ct-mtef}. We compute the occupations of instantaneous ground-state MOs given by \eqn{occupation} (see SI, \figSI{clamped-occupation} and \figSI{EF-occupation-evolution}), the \emph{ab-initio} NACs given by \eqs{nonadiabatic-coupling}{fhiaims-nacs} (see SI, \figSI{MO-derivative}), and the orbital spatial localization, determined by Mulliken analysis of the density~\cite{mullikenElectronicPopulation1955} (see SI, \figSI{water-contr-all}).

\begin{figure*}[ht]
	\includegraphics{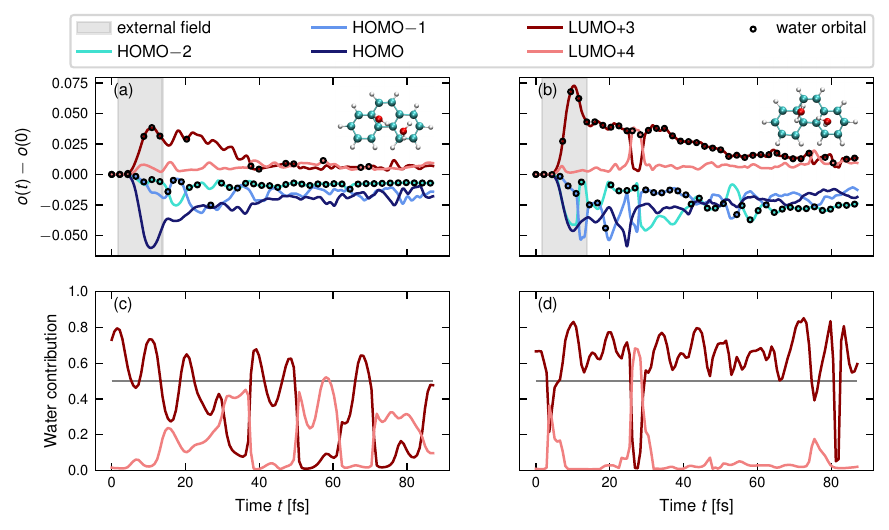}
	\caption{The change of the occupations $o$, as compared to the initial ground state, is shown for the MOs relevant for the charge transfer in (a) and (b) for trajectories T1 and T2, respectively. The circles mark MOs that are mostly localized on water. The initial geometries of each trajectory are shown in the top right corner. Panels (c) and (d) show the water contribution of the same two trajectories T1 and T2 based on a Mulliken analysis. MOs with a contribution larger than 0.5 (grey line) are counted as water orbitals.} \label{fig:MO-occ}
\end{figure*}

The majority of the population transfer is between phenanthrene-localized HOMO/HOMO$-$1 and the water-localized LUMO$+$3 (\fig{MO-occ}(a) and (b)). The two trajectories we  highlight next, exhibit either adiabatic or nonadiabatic charge transfer on LUMO$+$3.

For adiabatic charge transfer, we expect to see near-constant populations coupled with a smooth transition of the orbital density from water to phenanthrene. The change of nuclear geometry leads to a change of the character, in our case localization on phenanthrene or water, of the MOs. For nonadiabatic charge transfer, we expect near-constant localization coupled with a large change of population. This enables us to separate different nuclear coordinates or coupling to individual MOs. In this nonadiabatic case the nuclear motion introduces couplings between MOs of the form \eqn{fhiaims-nacs}, allowing them to interchange occupations and thus transfer electronic density between different parts of the complex. Our analysis shows that both charge-transfer channels are important in the present system.

\begin{figure}[ht]
    \centering
    \includegraphics{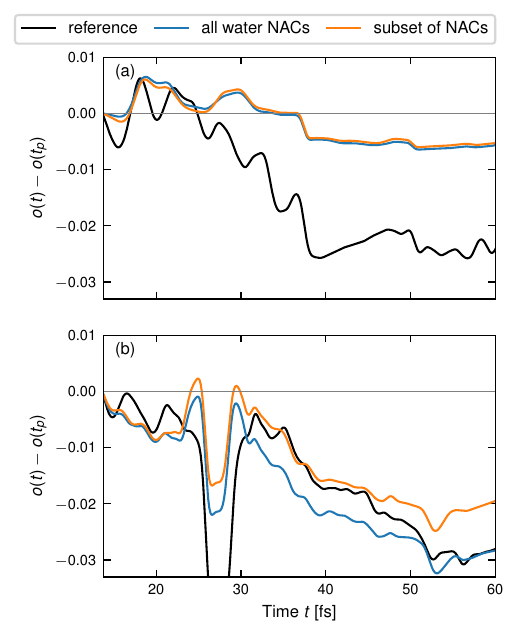}
    \caption{We use NACs to reconstruct the change in the occupation of LUMO+3 for the trajectories T1 in (a) and T2 in (b). The RT-TDDFT reference using \eqn{occupation} is shown in black. Also shown are the time-integrals of \eqn{occupation-evolution} using either all the NACs for the water nuclei or only the NACs involving the H$^{(1)}$ and H$^{(2)}$ atoms (see Fig.~\ref{fig:dimer_dist}) and orbitals LUMO+2$\ldots$+7.  The initial excitation (up to $t_p =$ \SI{13.78}{\femto\second}) is not shown, as our NAC analysis does not represent the interaction with an external field, as well as times after \SI{60}{\femto\second} where the occupation does not change anymore.}
    \label{fig:NACs}
\end{figure}

Of the two trajectories whose orbital occupations and localizations are plotted in \fig{MO-occ}, the trajectory T1 shows the clearest signs of adiabatic charge transfer on LUMO$+$3.  About \SI{30}{\femto\second} into the simulation the MO has transitioned to phenanthrene, whereas the population has not changed substantially up to this point in time. This is shown in more detail in \fig{MO-occ}(c): during the first \SI{36}{\femto\second} the water contribution to LUMO$+$3 decays from about 0.8 to  0.1. This smooth transition of the orbital from water to phenanthrene at a mostly constant population constitutes an adiabatic back-transfer of electronic density to phenanthrene. Later, once the MO is largely on phenanthrene, the population decays to zero. This behaviour is  partially captured by the calculated water NACs, which are dominated by contributions from two hydrogen nuclei and by couplings to MOs near LUMO$+$3, as shown in \fig{NACs}(a). Contributions from the phenanthrene NACs are likely significant, particularly once the orbital acquires substantial localization on phenanthrene. In the second half of the trajectory there are rapid exchanges between LUMO+3 and LUMO+4 (\fig{MO-occ}(c)), which happen when the two MOs are energetically close and thus the states switch. The switching of energy ordering between two states does not impact the charge transfer in any way, as this results only in a relabelling of the electronic states. A second trajectory in the SI shows adiabatic charge transfer as well (Figs. \ref{SI-fig:EF-occupation-evolution}(c) and \ref{SI-fig:water-contr-all}(c)) on the initially water-localized LUMO$+$4.

The trajectory T2 in \fig{MO-occ}, on the other hand, undergoes charge transfer that is almost entirely mediated by nonadiabatic couplings. LUMO$+$3 almost exclusively resides on water (\fig{MO-occ}(d)). A state switching at 25 to \SI{30}{\femto\second} is apparent in \fig{MO-occ}(b), but bears no consequence to the analysis. The change of the MO population is well described by the nonadiabatic couplings shown in \fig{NACs}(b). Only a few nuclear coordinates, the two hydrogen atoms in the acceptor molecule H$^{(1), (2)}$, and a small range of orbitals around LUMO+3 contribute significantly to the change in population. The MOs LUMO$+$2 to LUMO$+7$ are predominantly on phenanthrene, excluding of course LUMO$+$3. For this initial nuclear configuration the charge transfer on LUMO$+$3 is driven by the motion of two hydrogen atoms, which enables nonadiabatic couplings of the excited water MO to phenanthrene MOs.

At last, we note that phenanthrene orbitals can also contribute to charge-transfer dynamics, for example the HOMO in \fig{MO-occ}(a) regains electronic density after the external field is turned off. In this paper, we have not calculated NACs on all phenanthrene atoms given the high computational cost associated with them.
However, we note that we find a nonadiabatic charge transfer on two further trajectories presented in the SI, where the population of water-localized LUMO$+$3 decays (\figSI{EF-occupation-evolution}(d) and (e)). Here, however, the NACs computed only for the water molecules do not capture the population dynamics satisfactorily (\figSI{MO-derivative}(d) and (e)). This is most likely due to the missing contributions of the phenanthrene NACs in the calculations. The part that is captured by our calculated NACs is dominated by contributions from two hydrogen atoms and MOs around one water molecule (see SI, \figSI{NACs-integrated}). Populations, their derivatives and MO localization for all five trajectories are shown in the  SI Sec.~\ref{SI-sec:MO-analysis}.

\section{Conclusions \label{sec:conclusions}}
In this work, we have presented a workflow to model photoexcitation processes in real time. The electronic system is propagated quantum mechanically with RT-TDDFT, while the nuclei evolve classically with Ehrenfest dynamics. The sampling of ICs allows us to include finite-temperature and nuclear quantum effects. This results in an ensemble of trajectories being propagated with multitrajectory Ehrenfest dynamics.

We explore the effect of different sampling methods on the water dimer. We see the importance of NQEs in both the position and momentum distributions, where classical sampling leads to far too narrow distributions at \SI{60}{\kelvin}. Additionally, due to the large-amplitude motion, harmonic sampling is insufficient, especially for the covalent \ce{O-H} bonds. This is also reflected in the absorption spectrum, where harmonic sampling gives rise to spurious low-energy signals. Our results highlight the impact of the ICs on the outcome of excited state dynamics and the need to go beyond harmonic sampling in such an anharmonic system. We find that the quantum thermostat is a practical way of accounting for NQEs as well as anharmonicities and it compares favourably against PIMD. However, as also seen in the case of benzene, some care has to be taken when picking the parametrization of the QT to reduce energy flow from high to low frequency modes.

We finally apply the framework with QT sampling to study charge-transfer dynamics between phenanthrene and a water dimer. Here, nuclear dynamics greatly impacts the final charge distribution.
After an initial transfer of electronic density from phenanthrene to water caused by an electric pulse, we observe 
a transfer of electronic density back to phenanthrene.
An adiabatic channel that accounts for part of this effect involves a gradual relocation of a water MO onto phenanthrene. Analysis of nonadiabatic couplings shows that another important contributor is a nonadiabatic channel opened by the motion of the hydrogen nuclei in one of the water molecules. This motion couples the excited water MO to close-lying phenanthrene MOs and thus enables the transfer of electronic density without an accompanying MO relocation. Although it was not feasible to establish unambiguously in this study, we expect phenanthrene motion to also contribute to nonadiabatic charge transfer.

Finally, it is worth commenting on the extent to which the workflow proposed in this paper is genuinely feasible for extended systems, given the current capabilities of atomistic simulations. The sampling of ICs using molecular dynamics protocols used to be a formidable bottleneck in computer simulations. Nowadays, this bottleneck has been almost entirely overcome: the computational cost of simulating the sampling trajectories for the phenanthrene/water dimer complex was greatly reduced by using a MLIP, which was straightforward to train. The rapid development of foundational MLIPs will undoubtedly remove any remaining hurdles associated with this step. Consequently, the main bottleneck in our workflow is now the propagation of excited state Ehrenfest dynamics. Even with an efficient method such as RT-TDDFT, these simulations still entail an enormous computational effort. On the Raven HPC system each RT-TDDFT Ehrenfest step for the phenanthrene/water dimer complex takes 5.3 seconds on average, parallelized over one node (Intel Xeon Platinum 8360Y processors with 72 CPU cores per node), summing up to around 2650 CPU hours per \SI{90}{\femto\second} trajectory, with the time step we used. We believe that achieving robust ML-aided acceleration of excited state real-time electronic (and nuclear) propagation is the next big challenge in this field. Progress in this direction will greatly advance the simulation-assisted interpretation of experiments that are currently beyond the reach of our computational capabilities.

The results we presented  yield new insights into how UV irradiation can excite a charge transfer in PAH--water clusters and into the mechanisms by which nuclear motion impacts the charge distribution.
While molecular PAH–water complexes provide a tractable model for studying the coupled electronic and nuclear dynamics of carbon–water interactions, simulations of photoexcited extended interfaces such as graphene–water remain largely unexplored and computationally demanding. Already from our simulations at the molecular level we can draw some parallels to experimental findings showing that water dynamics enhances cooling of graphene electrons~\cite{electron-cooling}. Future work on such systems will be important for bridging the molecular and extended-interface regimes and for elucidating the mechanisms governing photoinduced energy and charge transfer at carbon–water interfaces.

\begin{acknowledgments}
H.B. and M.R. acknowledge fruitful discussions with Aaron Kelly regarding the MTEF method and regarding the benchmarks on benzene absorption spectra. M.R. and C.B. acknowledge funding by the European Research Council (ERC) Consolidator Grant (CoG) under the European Union’s Horizon Europe research and innovation programme (Grant agreement No. 101169761, Project Acronym QUADYMM). H.B. acknowledges funding by the European Union’s Horizon Europe research and innovation programme under the Marie Skłodowska-Curie Doctoral Networks grant agreement No. 101118915 – TIMES. G.T.~acknowledges support from the Alexander von Humboldt Foundation.
\end{acknowledgments}

\section*{Supplementary Material}

See the supplementary material for benchmarks of exchange-correlation functionals against DLPNO-CCSD(T) reference energies and a comparison of DFT and MLIP single-point energies for phenanthrene–water minima; details of the linear absorption spectrum calculations; calculation details and quantum thermostat benchmarks for benzene; the quantum thermostat parametrization for the water dimer, together with an analysis of O–H bond lengths and HOMO–LUMO gaps under harmonic sampling; transition dipole moments, Mulliken charges of all trajectories and the full molecular-orbital analysis of five trajectories for the phenanthrene/water dimer complex; and derivations of the propagation with nonadiabatic couplings.

\appendix
\section{Real-Time TDDFT%
\label{app:RT-TDDFT}}

Real-time time-dependent density-functional theory~\cite{grossIntroductionTDDFT2012, rungeDensityFunctionalTheory1984} provides a computationally efficient framework for directly propagating the electronic density in time. It has therefore become a widely used approach for simulating charge-transfer processes~\cite{chapmanUltrafastCoherent2011, yuChargeTransfer2022, andrearozziQuantumCoherence2013, laser-induced, guerriniVibronicDynamics2023, perrellaUnderstandingCharge2023, NQE_mtef} and more generally ultrafast electron dynamics in molecules and materials~\cite{yabanaTimedependentLocaldensity1996, xuRealTimeTimeDependent2024, lopataModelingFast2011, vibronic_spectra, livelyRevealingUltrafast2024, maRecentProgresses2016}.

We use RT-TDDFT as implemented in the FHI-aims program package~\cite{hekeleAllelectronRealtime2021}.  The electronic density $\rho(\boldsymbol{r}, t)$ is written in terms of single-particle Kohn--Sham orbitals $\psi_\alpha(\boldsymbol{r}, t)$,
\begin{equation}
    \label{eq:KS-density}
    \rho(\boldsymbol{r}, t) = \sum_{\alpha=1}^{N_\text{occ}} |\psi_\alpha(\boldsymbol{r}, t)|^2,
\end{equation}
where $\bm{r}$ is the electronic coordinate, $t$ denotes time, and the sum runs over the $N_{\text{occ}}$ occupied orbitals. These are propagated according to the time-dependent Kohn--Sham equations
\begin{equation}
    \label{eq:TDKSE}
    \iu \hbar \frac{\partial}{\partial t} \psi_\alpha(\boldsymbol{r}, t) = \hat{H}^\text{KS} [\rho] (\boldsymbol{R}, t) \, \psi_\alpha (\boldsymbol{r}, t)
\end{equation}
with the Hamiltonian 
\begin{equation}
    \label{eq:KS-hamiltonian}
    \begin{aligned}
    \hat{H}^\text{KS} [\rho] (\boldsymbol{R}, t) & = \hat{T}_{\text{el}} + v_\text{en}(\boldsymbol{r}, \boldsymbol{R}) + v_\text{ext}(\boldsymbol{r}, t) \\
     & + v_\text{H}[\rho] (\bm{r})  + v_\text{xc}[\rho] (\bm{r}).
    \end{aligned}
\end{equation}
For brevity, we have omitted the explicit dependence of the electronic density $\rho \equiv \rho(\bm{r},t)$ and the nuclear positions $\bm{R} \equiv \bm{R}(t)$ on their arguments. The first two terms in the Hamiltonian are the electronic kinetic-energy operator, $\hat{T}_{\text{el}}$, and the electron-nuclei electrostatic potential, $v_{\text{en}}$. The next term, $v_{\text{ext}}$, is the contribution to the electronic energy from an external potential. The remaining two terms, which are functionals of the electronic density, are the Hartree and XC potentials, $v_{\text{H}}$ and $v_{\text{xc}}$, respectively.

The system is initialized in the ground state. To this end, a DFT calculation is performed that yields the starting orbitals and density at $t = 0$. The electronic excitation is simulated in real time and is induced by the interaction with an external electric field $\boldsymbol{E}(t)$ within the dipole (long-wavelength) approximation~\cite{ext-field}. The external potential is thus
\begin{equation}
    \label{eq:V-ext}
    v_\text{ext}(\bm{r}, t) = e \boldsymbol{r} \cdot \boldsymbol{E}(t),
\end{equation}
where $e$ is the elementary charge. The FHI-aims implementation of RT-TDDFT relies on the adiabatic approximation for the exchange-correlation potential~\cite{grossIntroductionTDDFT2012}, whereby $v_\text{xc}$ is substituted with a static XC potential evaluated at the time-dependent electronic density $\rho(\bm{r},t)$. The other terms are known exactly. We note that the adiabatic approximation for the XC functional is not the same as the adiabatic approximation to nuclear-electronic dynamics. In fact, RT-TDDFT furnishes us with a practical means of simulating nuclear-electronic nonadiabaticity at the level of Ehrenfest dynamics~\cite{Casida2012,Alonso2012}.

\section{Multitrajectory Ehrenfest dynamics%
\label{app:MTEF}}

Ehrenfest dynamics offers a computationally efficient description of coupled electron–nuclear motion, and performs best at short times after photoexcitation~\cite{tenbrinkRealtimeNonadiabatic2022}. While its mean-field character does not describe effects such as wavepacket branching~\cite{xuBranchingCorrected2020, liWhatMissing2023} and violates detailed balance at longer timescales~\cite{amatiDetailedBalance2023}, it provides a practical and widespread approach for following the initial nuclear response to photoexcitation~\cite{yuChargeTransfer2022, andrearozziQuantumCoherence2013, laser-induced, guerriniVibronicDynamics2023, NQE_mtef, vibronic_spectra, livelyRevealingUltrafast2024, maRecentProgresses2016}.

Multitrajectory Ehrenfest dynamics describes the time evolution of a system of quantum electrons interacting with classical nuclei. It can be derived from the mixed quantum-classical Liouville equation (QCLE)\cite{QCLE, AlmostClassical}. In the MTEF approach any correlations between nuclei and electrons are neglected, making it a mean-field theory. The classical time evolution of the nuclear density is assumed to decompose into contributions from $N_\text{traj}$ independent trajectories~\cite{LiouvilleEquations}. The electronic subsystem time propagation is  governed by the quantum Liouville--von Neumann equation. The electrons are not constrained to the ground state and couple nonadiabatically to the nuclear motion. This can be propagated without explicitly evaluating the adiabatic surfaces and nonadiabatic couplings with  RT-TDDFT\cite{Alonso2012, crespo-oteroRecentAdvances2018, maRecentProgresses2016}. According to the QCLE derivation~\cite{QCLE, AlmostClassical}, the initial nuclear phase-space coordinates should be sampled from the quantum Wigner distribution~\cite{Wigner_function}, and doing so correctly incorporates nuclear quantum statistics into MTEF.

The dynamics of the electronic and nuclear degrees of freedom are coupled in the following manner: for each independent trajectory the nuclear positions $\boldsymbol{R}$ and momenta $\boldsymbol{P}$ evolve according to Hamilton's equations of motion,
\begin{equation} \label{eq:nuclei-dynamics}
    \dv{\bm{R}}{t} = \frac{\partial H_\text{n}^\text{eff}}{\partial \bm{P}} = \frac{\bm{P}}{M}, \quad \dv{\bm{P}}{t} = -\frac{\partial H_\text{n}^\text{eff}}{\partial \bm{R}},
\end{equation}
with an effective Hamiltonian $H_\text{n}^\text{eff}$
\begin{multline}
    H_\text{n}^\text{eff}(\boldsymbol{R}, \boldsymbol{P}, \rho(t)) = T_\text{n}(\boldsymbol{P}) + V_\text{nn}(\boldsymbol{R}) + \\
    \int v_\text{en}(\boldsymbol{r}, \boldsymbol{R}) \rho(\boldsymbol{r}, t) \dd{\bm{r}} + V_\text{ext}(\boldsymbol{R}, t)
\end{multline}
that contains the nuclear kinetic energy $T_\text{n}(\boldsymbol{P})$ and the nuclei-nuclei Coulomb interaction $V_\text{nn}(\boldsymbol{R})$. The third term describes the interaction with the electrons, averaged over the instantaneous electronic density at time $t$. Therefore, the nuclei evolve nonadiabatically on a mean-field potential. The interaction with the external field is analogous to \eqn{V-ext} and takes the form
\begin{equation}\label{eq:V-ext-nuclear}
    V_\text{ext}(\boldsymbol{R}, t) = -\bm{\mu}_\text{n}(\bm{R}) \cdot \bm{E}(t),
\end{equation} 
where $\bm{\mu}_\text{n}$ is the nuclear dipole moment.

Expectation values of a position-dependent observable $A(\boldsymbol{r}, \boldsymbol{R})$, such as the dipole moment, are evaluated as averages over the nuclear phase space
\begin{multline}\label{eq:dipole-av}
    \langle A(t) \rangle  = \int \dd{\bm{R}} \dd{\bm{P}} \dd{\bm{r}}  A(\bm{r}, \bm{R}) W(\bm{R}, \bm{P}) \rho(\bm{r}, t | \bm{R}, \bm{P}) \\
    = \lim_{N_{\text{traj}} \to \infty}\frac{1}{N_\text{traj}} \sum_{k=1}^{N_\text{traj}} \int \dd{\bm{r}}  A(\boldsymbol{r}, \boldsymbol{R}^k) \rho^k(\boldsymbol{r}, t).
\end{multline}
Here $\rho(\bm{r}, t | \bm{R}, \bm{P})$ is the electronic density, given the nuclear phase-space coordinates. The integral over nuclear phase space is evaluated by importance sampling, as a sum over $N_\text{traj}$ trajectories whose ICs, $\bm{P}^{k}(0)$ and $\bm{R}^{k}(0)$, are sampled from the Wigner distribution. The nuclear configuration $\bm{R}^k$ and electronic density $\rho^k$ of a trajectory $k$ evolve independently from the other trajectories, according to \eqn{nuclei-dynamics} and \eqt{KS-density}{TDKSE}, respectively.

The single-trajectory Ehrenfest method is obtained by setting $N_\text{traj} = 1$ and usually initializes the nuclei at their equilibrium configuration. Albeit less mathematically justified than the multitrajectory method, it has been employed in several \textit{ab initio} studies due to its reduced cost of simulation~\cite{guerriniVibronicDynamics2023, andrearozziQuantumCoherence2013}. It is only expected to perform well when the systems are rather rigid and zero-point motion is not relevant. STEF completely neglects NQEs and can lead to overcoherence since the electronic state is tied to only one classical trajectory. Thus it can fail in cases where MTEF provides an accurate description~\cite{Scheidegger.Vanicek.2025, scheideggerThawedGaussian2026}. However, the sampling of the exact nuclear Wigner function for MTEF proves prohibitive for systems with more than a few degrees of freedom.

\section{Sampling the nuclear initial conditions%
\label{app:thermal-wigner}}
The Wigner quasiprobability distribution~\cite{Wigner_function} of a system with $N_\text{n}$ nuclei described by the Hamiltonian $\hat{H}_\text{n}$ at inverse temperature $\beta = 1/\kB T$ is
\begin{multline}\label{eq:Wigner}
    W(\boldsymbol{R}, \boldsymbol{P}) = \frac{1}{Z(2 \pi \hbar)^{3N_\text{n}}} \int d\boldsymbol{\Delta} \ \eu[\frac{\iu \boldsymbol{P}}{\hbar} \cdot \boldsymbol{\Delta}] \\
    \bra{\boldsymbol{R} - \frac{\boldsymbol{\Delta}}{2}} \eu[-\beta \hat{H}_\text{n}] \ket{\boldsymbol{R} + \frac{\boldsymbol{\Delta}}{2}},
\end{multline}
where $Z$ is the partition function. However, the analytic form of the Wigner function is not generally known and a numerical calculation is typically not feasible for multi-dimensional systems. The phase factor in the integral $\eu[\frac{\iu \boldsymbol{P}}{\hbar} \cdot \boldsymbol{\Delta}]$ becomes unmanageable due to its rapid oscillations at high momenta~\cite{pleSamplingThermal2019}. 

The approximations described here circumvent the Fourier integral in \eqn{Wigner} and yield positive definite distributions that are compatible with the importance sampling evaluation of expectation values in \eqn{dipole-av}. Now, in general, the Wigner function being approximated can have negative regions~\cite{Wigner_function, pleSamplingThermal2019, cvjetinovicInitialConditions2026a}, hence its designation as a \emph{quasi}probability distribution. However, the function is rigorously positive definite in the harmonic and classical limits, which justifies approximating it as such in our applications.
In the following we outline different approximations for the sampling of ICs and the benchmarking thereof.

\paragraph*{Harmonic approximation} 
An efficient approximation to the Wigner distribution of a general system is to treat the potential $V(\bm{R})$ as harmonic \cite{IC_nonadiabatic, gs_photolysis, cvjetinovicInitialConditions2026a, laser-induced, vibronic_spectra, livelyRevealingUltrafast2024}. The potential is expanded to second order in the positions around the equilibrium configuration $\bm{R}^0$, with the mass-weighted coefficients of the second order terms being given by the dynamical matrix
\begin{equation} \label{eq:mass-weighting}
    \vb{\mathcal{H}}_{lm} = \frac{1}{\sqrt{M_l M_m}} \frac{\partial^2 V}{\partial \boldsymbol{R}_l \partial \boldsymbol{R}_m} \at[\Big]{\boldsymbol{R}=\boldsymbol{R}^0}.
\end{equation}
Its diagonalizing orthogonal transform $\vb{D}$ fulfils the relation $\vb{D}^T \vb{\mathcal{H}} \vb{D} = \vb{\Omega}$, where $\vb{\Omega}_{ij} = \omega_i^2 \delta_{ij}$ is diagonal and  $\omega_i$ are the normal-mode frequencies. The orthogonal transformation $\vb{D}$ relates the dimensionless normal-mode positions $Q_i$ and momenta $S_i$ to the original phase-space coordinates via
\begin{align} \label{eq:nm-transform}
    R_l & = R_l^0 + \sum_i \sqrt{\frac{\hbar}{M_l \omega_i}} D_{li} Q_i, \\
    P_l & = \sum_i \sqrt{\hbar \omega_i M_l} D_{li} S_i.
\end{align}

Written in terms of the normal-mode coordinates, the thermal Wigner function for the multidimensional harmonic oscillator can be factorized. Each factor depends only on one normal-mode position or momentum $X_i$  and has the form~\cite{hilleryDistributionFunctions1984}
\begin{equation} \label{eq:nm-wigner} 
   W(X_i) = \sqrt{\frac{\tanh (\beta \hbar \omega_i /2)}{\pi}} \exp[ - \tanh(\frac{\beta \hbar \omega_i}{2})  X_i^2 ].
\end{equation}
The functional form of the distribution is the same as for a classical harmonic oscillator $W_\text{cl}(X_i) \propto \eu[-\frac{\beta \hbar \omega_i}{2} X_i^2]$, except the variances of the Gaussian distributions are different. Therefore, a normal mode can be associated with an effective temperature
\begin{equation}\label{eq:Teff}
    T_\text{eff}^{(i)} = \frac{\hbar \omega_i}{2 \kB} \coth (
    \frac{\beta\hbar\omega_i}{2})
\end{equation}
that depends on its frequency and the temperature. Provided that the nuclear potential is near-harmonic, the Wigner distribution can be sampled approximately by drawing the dimensionless normal-mode coordinates $(S_i,Q_i)$ from the Gaussian distribution  parameterized by the corresponding effective temperature. However, this approach becomes untenable for systems far from the harmonic limit.

\paragraph*{Quantum thermostat} 
According to \eqn{Teff}, the thermal Wigner distribution for a one-dimensional harmonic oscillator can be sampled exactly by thermalizing classical phase-space coordinates at the elevated temperature $T_\text{eff}$. However, different normal-mode frequencies $\omega_i$ have different effective temperatures. 

The quantum thermostat~\cite{NQE-thermostat, colored-noise} uses non-equilibrium dissipative dynamics that breaks the fluctuation-dissipation theorem~\cite{kuboFluctuationdissipationTheorem1966}, which allows it to reach a steady-state distribution where every normal mode is at the corresponding effective temperature. Furthermore, this is accomplished without ever needing to explicitly define the underlying normal modes, which makes it possible to apply quantum thermostatting, e.g., to simulations of liquids~\cite{Ceriotti2012}. Anharmonic coupling between the modes is included approximately by running classical dynamics on the correct anharmonic potential $V$. 

The propagation of nuclear positions and momenta is governed by a non-Markovian GLE, which in practice is implemented as Markovian Langevin dynamics in an extended  space~\cite{gardinerHandbookStochastic2002, moriTransportCollective1965, ceriottiNovelFramework2010}. This is achieved by augmenting the physical phase space with auxiliary momenta $\boldsymbol{s}$ satisfying the equations of motion
\begin{equation} \label{eq:gle}
    \Dot{R} = \frac{P}{M}, \quad
    \begin{pmatrix}
    \Dot{P}\\
    \Dot{\boldsymbol{s}}\\
    \end{pmatrix}
    = \begin{pmatrix}
        -\frac{\partial V}{\partial R} \\
        0 \\
    \end{pmatrix}
    - \vb{A}_p
    \begin{pmatrix}
        P \\
        \boldsymbol{s}\\
    \end{pmatrix}
    + \vb{B}_p
    \boldsymbol{\xi},
\end{equation}
where $\boldsymbol{\xi}$ is a vector of uncorrelated Gaussian random numbers. The matrices $\vb{A}_p$ and $\vb{B}_p$ are optimized such that the normal modes in a specific frequency range thermalize at the correct $T_\text{eff}$ in the harmonic limit. Moreover, the matrices are picked to reduce to standard Langevin dynamics in the classical limit, making the QT exact in both the harmonic and classical limits. These requirements, however, do not fix all degrees of freedom of the matrices and different parametrizations are possible.

One drawback of this method is the possibility of zero-point energy leakage. This occurs due to anharmonicities enabling energy transfer from high-frequency to low-frequency modes~\cite{huppertSimulationNuclear2022a}. A stronger coupling to the thermostat can mitigate this issue. However, this overdampens the slow degrees of freedom and can lead to unfeasibly long simulation times. Additionally, dynamical properties such as vibrational spectra are strongly distorted~\cite{huppertSimulationNuclear2022a, NQE-thermostat, rossiFineTuning2018}.

\paragraph*{Path-integral molecular dynamics} 
It is not a priori known how well a quantum thermostat parametrization performs, therefore we use path-integral molecular dynamics~\cite{feynman2010quantum,Tuckerman, PIMD_isomorphism, PIMD_KCl, PIMD_thermo} methods to assess the accuracy of distributions of position and momentum observables. PIMD samples the quantum canonical partition function by representing each atom with a classical ring polymer. The ring polymer of an $N_\text{n}$-atom molecule is described by the Hamiltonian
\begin{multline}\label{eq:H_RP}
    H_P = \sum_{a=1}^P \Bigg\{ \sum_{\nu=1}^{N_\text{n}} \left( \frac{[\boldsymbol{p}_a^{(\nu)}]^2}{2 M_\nu} + \frac{M_\nu \omega_P^2}{2} [\boldsymbol{q}_{a}^{(\nu)} - \boldsymbol{q}_{a+1}^{(\nu)}]^2 \right) \\
    + V(\boldsymbol{q}_a^{(1)}, \ldots, \boldsymbol{q}_a^{(N_\text{n})}) \Bigg\}
\end{multline}
which has $P$ beads connected by harmonic springs of frequency $\omega_P = P/\beta\hbar$. The position distributions and general position-dependent estimators can be constructed from the sampled bead positions. The momenta of the ring polymer are fictitious, making it more complicated to compute momentum-dependent estimators~\cite{hermanPathIntegral1982}. Hence, the full Wigner function cannot, in general, be sampled with PIMD.

However, the momentum distribution of an atom $\nu$
\begin{multline}\label{eq:momentum-distribution}
    n(\boldsymbol{p}^{(\nu)}) = \frac{1}{(2 \pi \hbar)^3} \int \ d\boldsymbol{\Delta} \  \eu[\frac{\iu}{\hbar}\boldsymbol{p}^{(\nu)} \cdot \boldsymbol{\Delta}] \ \eta^{(\nu)}(\bm{0}, \bm{\Delta})
\end{multline}
can be computed by slightly modifying the ring-polymer Hamiltonian. The off-diagonal position matrix element 
\begin{multline}
    \eta^{(\nu)}(\bm{0}, \bm{\Delta}) = \frac{1}{Z} \int d\{\boldsymbol{q}\} 
    \bra{\boldsymbol{q}^{(1)}, \ldots, \bm{q}^{(\nu)}, \ldots, \boldsymbol{q}^{(N_\text{n})}} \\
    \eu^{- \beta \hat{H}_\text{n}} \ket{\boldsymbol{q}^{(1)}, \ldots, \boldsymbol{q}^{(\nu)} + \boldsymbol{\Delta}, \ldots  \boldsymbol{q}^{(N_\text{n})}}
\end{multline}
requires an open path, i.e., no spring between the first and last bead of atom $\nu$. A spherical average over azimuthal $\phi$ and polar $\theta$ angles gives the normalized radial momentum distribution
\begin{equation}
    n(|\bm{p}^{(\nu)}|) = \frac{|\bm{p}^{(\nu)}|^2}{4 \pi} \int_0^{2\pi} d\phi \ \int_0^\pi d \theta \sin (\theta) \ n(\boldsymbol{p}^{(\nu)}). 
\end{equation}
An estimator of the distance between the two beads with an open path can be constructed from the positions sampled during the dynamics and used to calculate this distribution~\cite{momentum_ipi, open_path1}.

\section{Orbital population analysis%
\label{app:nacs}}
To understand the impact nuclear motion has on charge transfer in the phenanthrene/water dimer complex, we analyse the occupations of the ground state molecular orbitals~\cite{perrellaUnderstandingCharge2023, chapmanUltrafastCoherent2011, guerriniVibronicDynamics2023}. During a charge transfer, electrons move between the MOs localized on phenanthrene and those on water. Therefore, investigating those MOs gives insight into the mechanism behind the transfer. The occupation of such a MO can be computed as
\begin{equation}\label{eq:occupation}
    o_i = \sum_\alpha |c_{i\alpha}|^2,
\end{equation}
where $c_{i\alpha}$ is the projection of the instantaneous RT-TDDFT orbital $\ket{\psi_\alpha}$ from \eqn{TDKSE}  onto the ground state orbital $\ket{\phi_i}$ at the same nuclear geometry $c_{i\alpha} = \bra{\phi_i}\ket{\psi_\alpha}$.

A charge transfer can be induced by applying an external field that transfers population from occupied phenanthrene orbitals to virtual water orbitals. Apart from the interaction with an external field, nuclear motion too enables a significant change in the MO populations. We use nonadiabatic couplings to elucidate which nuclear motion enables population transfer, and where the population is channelled. The evolution of the projection coefficients can be approximated in terms of nonadiabatic couplings~\cite{zhaoNonadiabaticCoupling2023}

\begin{equation} \label{eq:nonadiabatic-evolution}
    \dv{c_{j\alpha}}{t} = -\frac{\iu}{\hbar} \varepsilon_j c_{j\alpha} - \sum_m \dot{R}_m \sum_i d_{ji}^m c_{i\alpha},
\end{equation}

\begin{equation} \label{eq:nonadiabatic-coupling}
    d_{ij}^m = \bra{\phi_i} \frac{\partial}{\partial R_m} \ket{\phi_j}.
\end{equation}
Here $\varepsilon_j$ is the orbital energy, $\dot{R}_m$ is the velocity of a nuclear coordinate $m$ and $d_{ji}^m$ is a nonadiabatic coupling between two MOs $\ket{\phi_{i, j}}$ arising from the motion of $m$. This nonadiabatic coupling can be computed from electron-phonon coupling matrix elements $e_{ij}^m$, as for example implemented in FHI-aims~\cite{boxInitioCalculation2023}
\begin{equation}\label{eq:fhiaims-nacs}
    d_{ij}^m = \frac{1}{\varepsilon_j - \varepsilon_i}e_{ij}^m.
\end{equation}

The propagation in terms of nonadiabatic couplings in \eqn{nonadiabatic-evolution} is approximate, as the Kohn--Sham Hamiltonian [see \eqn{KS-hamiltonian}] depends on the density $\rho$, which is different in the case of ground state DFT and excited state RT-TDDFT. Thus the MOs are not adiabatic eigenfunctions of the time-dependent Kohn--Sham Hamiltonian. Moreover, when an external field is applied the time-dependent Hamiltonian has an additional term not present in the ground state. Nevertheless, in the case of a vanishing external field and for electrons mostly in the ground state, we can expect \eqn{nonadiabatic-evolution} to be valid. A detailed derivation of this is given in Sec.~\ref{SI-sec:nonadiabatic-derivation}.

Using \eqs{occupation}{nonadiabatic-evolution} we can derive the time derivative of the MO occupation~\cite{guerriniVibronicDynamics2023}
\begin{equation} \label{eq:occupation-evolution}
    \dv{o_i}{t} = 2 \ \text{Re} \left[ - \sum_\alpha \sum_m \dot{R}_m \sum_j d_{ij}^m c_{j\alpha} c_{i \alpha}^*\right].
\end{equation}
Since this decomposes into sums over the nuclear coordinates $m$ and MOs $j$, we may easily identify different contributions to the population change.

\bibliography{references.bib}

\end{document}

\title{Supplementary Information: The Signatures of Nuclear Motion in Electronic Excited State Dynamics of
Water Complexes}

\author{Hannah Bertschi}
\email{hannah.bertschi@mpsd.mpg.de}
\affiliation{MPI for the Structure and Dynamics of Matter, Luruper Chaussee 149, 22761 Hamburg, Germany}

\author{Connor L. Box}
\affiliation{Yusuf Hamied Department of Chemistry, University of Cambridge, Cambridge, UK}

\author{George Trenins}
\affiliation{MPI for the Structure and Dynamics of Matter, Luruper Chaussee 149, 22761 Hamburg, Germany}

\author{Mariana Rossi}
\email{mariana.rossi@mpsd.mpg.de}
\affiliation{MPI for the Structure and Dynamics of Matter, Luruper Chaussee 149, 22761 Hamburg, Germany}
\affiliation{Yusuf Hamied Department of Chemistry, University of Cambridge, Cambridge, UK}
\date{\today}

\maketitle
\onecolumngrid
\vspace{-3em}

\section{Phenanthrene/water dimer complex: Sampling}

\subsection{Benchmark of functionals for a single water molecule on phenanthrene}\label{sec:phenanthrene-functionals}
Our choice of RPBE with D3 dispersion corrections is justified by a comparison of different functionals with D3 \cite{d3-correction} or dispersion based on Hirshfeld partitioning (TS) \cite{vdw_hirshfeld}. We carry out single point calculations of minima identified in \refx{tunneling_phenanthrene} (see Fig. 1 of the reference paper for the different geometries) of a single water molecule on phenanthrene. These five structures probe different adsorption sites of the water molecule. Additionally, the same structures are evaluated with the water molecule displaced \SI{1}{\angstrom} away from phenanthrene.

\begin{figure*}[h]
	\includegraphics{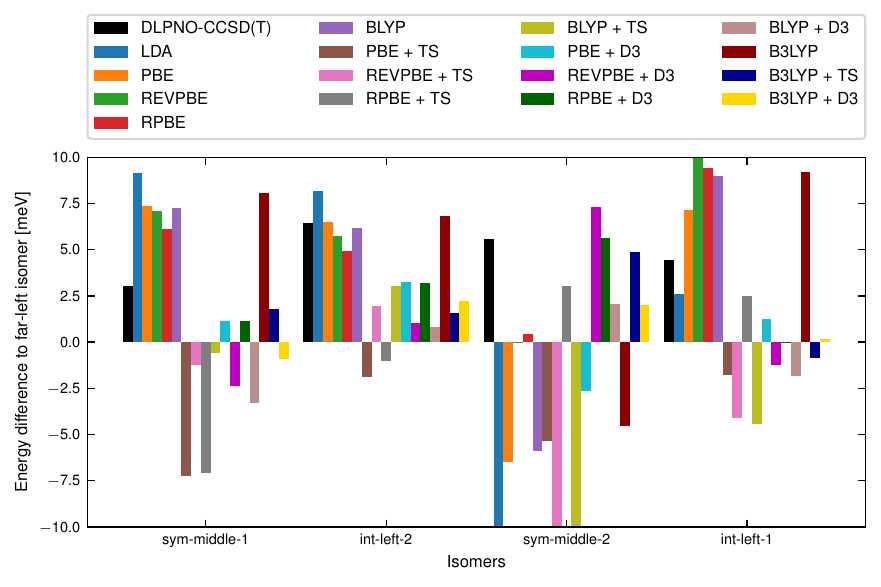}
	\caption{Energies of the five minima from \refx{tunneling_phenanthrene} relative to the far-left isomer. The DLPNO-CCSD(T) results are extrapolated from results with cc-pVDZ up to cc-pV5Z bases.  %
	\label{fig:CC-benchmark}}
\end{figure*}

As reference we use DLPNO-CCSD(T) calculations run with ORCA\cite{neeseSoftwareUpdate2025, riplingerEfficientLinear2013, riplingerNaturalTriple2013}, with tight PNO and SCF settings and bases of cc-pVDZ up to cc-pV5Z. A complete basis set (CBS) extrapolation is done separately for the Hartree-Fock and correlation part of the total energy by doing a least squares fit for each. The Hartree-Fock energy $E_X^\text{HF}$ at a certain cardinal number of the basis set (X = 2: DZ, 3: TZ, 4: QZ and 5: 5Z) is assumed to have the following form
\begin{equation}
    E_X^\text{HF} = E_\infty^\text{HF} + A e^{- \alpha X},
\end{equation}
where $E_\infty^\text{HF}$, $A$ and $\alpha$ are parameters in the fit. We fit the correlation energy $E_X^\text{corr}$ as
\begin{equation}\label{eq:CBS-corr}
    E_X^\text{corr} = E_\infty^\text{corr} + \frac{B}{X^\beta}.
\end{equation}
with parameters $E_\infty^\text{corr}$, $B$ and $\beta$ \cite{varandasStraighteningHierarchical2018}. The CBS limit of the total energy is then simply a sum of the two energy contributions
\begin{equation}
 E_\infty^\text{tot} = E_\infty^\text{HF} + E_\infty^\text{corr}.
\end{equation}

The energy difference to the lowest energetic minimum is shown in \fig{CC-benchmark}. None of the DFT results reproduce the energy ordering of the coupled-cluster reference. RPBE with D3 gives the smallest average absolute error (\SI{2.39}{\milli\electronvolt}) followed by B3LYP with TS (\SI{3.02}{\milli\electronvolt}).

\begin{figure*}[h]
	\includegraphics{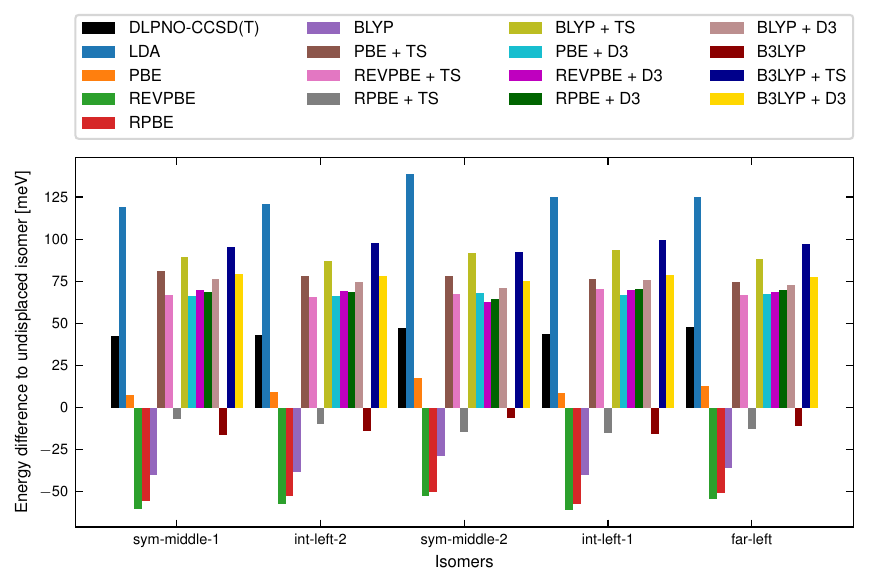}
	\caption{Energy difference between water displaced by \SI{1}{\angstrom} from phenanthrene and undisplaced geometries. The DLPNO-CCSD(T) results are extrapolated from results with cc-pVDZ up to cc-pV5Z bases.  %
	\label{fig:CC-benchmark-far}}
\end{figure*}

The energy difference of structures with rigidly displaced water molecule away from phenanthrene by \SI{1}{\angstrom} shows only a small dependence on the adsorption site (\fig{CC-benchmark-far}). LDA overbinds the complex while GGA or hybrid functionals underbind it. Adding dispersion interactions improves on that. Again RPBE with D3 corrections does well with an average absolute error of \SI{23.62}{\milli\electronvolt}, although REVPBE with D3 (\SI{23.35}{\milli\electronvolt}), PBE with D3 (\SI{22.05}{\milli\electronvolt}) and REVPBE with TS (\SI{22.64}{\milli\electronvolt}) are slightly better.

The DFT as well as the coupled RT-TDDFT and Ehrenfest simulations are carried out with the RPBE functional with D3 corrections in FHI-aims based on this benchmark. Of all the functionals compared here, it is the best for describing the energies of local minima and also performs well for structures with displaced water molecule.

\subsection{Single point energies with DFT and the MLIP}\label{sec:SP-energies}
\begin{figure*}[h]
	\includegraphics{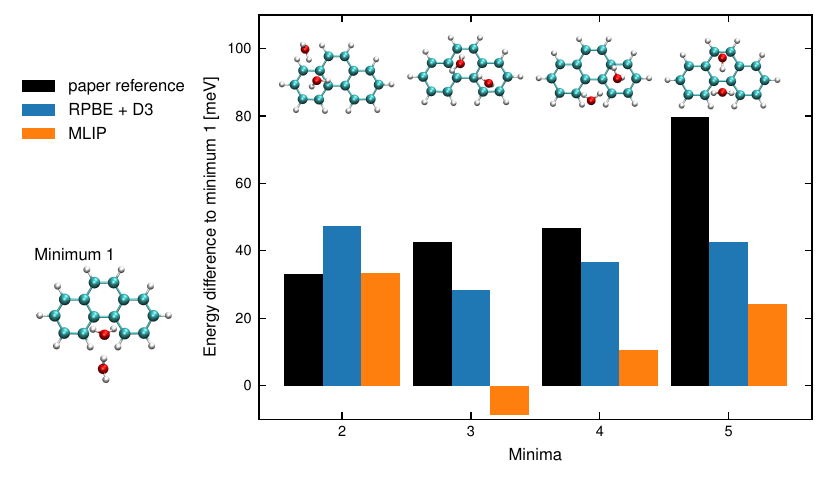}
	\caption{Comparison of single point energies of minima shown in \refx{phen-water-clusters} Fig. S15 to calculations with DFT and a MLIP trained on the ab initio data.%
	\label{fig:minima-SP}}
\end{figure*}
\Fig{minima-SP} shows the energies of minima identified in \refx{phen-water-clusters} compared to those from our DFT calculations and MLIP evaluations. RPBE with D3 corrections and the reference MP2/aug-cc-pVDZ energies deviate only up to \SI{40}{\milli\electronvolt}. The MLIP does not exactly capture the RPBE + D3 energies, although it was trained on this data.

We find a similar behaviour on the local minima shown in \fig{phen-wat}(a-d). These were optimized on the MLIP and the energies relative to the structure in \fig{phen-wat}(a) are shown in \tab{local-energy}.

\begin{table}
    \centering
    \begin{tabular}{c|c|c|c}
       & b & c & d \\
    \hline
    MLIP & 5.0 & 10.6 & 24.5 \\
    \hline
    DFT & 17.6 & -30.1 & -2.0 \\
    \end{tabular}
    \caption{Energy difference of the minima in \fig{phen-wat}(a-d) relative to the one in (a) in \si{\milli\electronvolt}.}
    \label{tab:local-energy}
\end{table}

\clearpage
\section{Linear absorption spectrum 
\label{sec:linear_spec}}
The linear absorption spectrum of a finite system can be calculated via Fourier transform of the total dipole moment $\bm{\mu}(t)$ after excitation. We treat the nuclear dynamics $\bm{R}(t)$ classically with Ehrenfest dynamics trajectories, while the electronic density $\rho(\bm{r}, t)$ is propagated with RT-TDDFT. The total dipole moment thus has contributions from the classical nuclei $\boldsymbol{\mu}_{n}(t)$ and the quantum electrons $\boldsymbol{\mu}_{e}(t)$ given by
\begin{equation}\label{eq:dipole}
    \boldsymbol{\mu}(t) = \boldsymbol{\mu}_{n}(t) + \boldsymbol{\mu}_{e}(t) = \sum_A Z_A \boldsymbol{R}_A(t) -\int \rho(\boldsymbol{r}, t) \boldsymbol{r} \dd{\boldsymbol{r}}.
\end{equation}
The sum goes over all nuclei $A$, which have charge $Z_A$ and positions $\bm{R}_A(t)$. We consider electronic excitations by an electric field of the approximate form $E_x(t) \approx \kappa \delta(t)$ with $\kappa \ll 1$ and $x$ being the direction of the polarization. The linear absorption spectrum is then given by the Fourier transform of the total dipole moment\cite{absorption}
\begin{equation} \label{eq:linear-spec}
    I_x(\omega) \propto \omega \text{Im} \int_{t_0}^{t_f} \eu[ \iu \omega t] \frac{1}{\kappa} \left( \mu_x(t) - \mu_x^\text{(eq)} \right) \dd{t}
\end{equation}
with $t_0 = 0$ and $t_f \to \infty$. $\mu_x(t)$ is the component of the dipole moment in the same direction as the polarization of the field and $\mu_x^\text{(eq)}$ is its value without any external field. For a polarization direction averaged absorption spectrum, three simulations with polarization orthogonal to each other have to be carried out and their results averaged.

The field available in FHI-aims for RT-TDDFT and Ehrenfest dynamics is of the form
\begin{equation} \label{eq:delta-field}
 \boldsymbol{E}(t) = \boldsymbol{E}_0 \exp \left(\frac{t - t_c}{w} \right) \left[ 1 +  \exp \left(\frac{t - t_c}{w} \right)\right]^{-2},
\end{equation}
which is peaked around time $t_c$, has a FWHM value of $2w\sqrt{2 \log (2)}$ and a maximum intensity of $E_0/4$. To sufficiently resemble a weak delta peak the width $w$ and intensity $E_0$ have to be chosen small enough.

For a Dirac delta field the starting time $t_0$ in the integration in \eqn{linear-spec} corresponds to the time of excitation. For a field of finite width, as in \eqn{delta-field}, we choose $t_0$ such that
\begin{equation}
 \int_{t_0}^\infty E(t) \dd{t} = \frac{1}{2} \int_{0}^\infty E(t) \dd{t}
\end{equation}
is fulfilled. The simulation starts at $t=0$ and for the spectrum times $t \geq t_0$ are considered. If $t_c - w \gg 0$ this means $t_0 = t_c$, else $t_0 > t_c$. We find this gives mostly positive spectra $I_x(\omega) \geq 0, \ \forall \omega$, while other times $t_0$ can result in significantly negative amplitudes.

After the excitation the dipole moment oscillates at frequencies corresponding to electronic transitions. A finite simulation time $T_\text{tot}$ suddenly cuts off these oscillations, which results in wiggles in the Fourier transform \eqn{linear-spec}. This can be suppressed by damping the dipole moment before the Fourier transform\cite{yabanaRealtimeRealspace2006}. We use exponential damping
\begin{equation}
 f(t) = \eu [-\gamma t], \quad \gamma = 3/T_\text{tot}.
\end{equation}
The time-dependent dipole is thus replaced with $(\mu_x(t) - \mu_x^\text{(eq)}) \to (\mu_x(t) - \mu_x^\text{(eq)}) \cdot f(t)$ before carrying out the Fourier transform.

\clearpage
\section{Benzene molecule%
\label{sec:benzene}}

\subsection{Calculation details
\label{sec:benzene-calculation}}
Benzene is simulated with a PBE\cite{pbe} exchange-correlation functional and the default tight basis set of FHI-aims\cite{blumInitioMolecular2009, blumRoadmapAdvancements2026} for both ground state DFT and excited state RT-TDDFT simulations. The parameters for the electric field are $t_c = 0$, $w = $ \SI{0.8}{\au}, $E_0 = $ \SI{0.04}{\au} (see \eqn{delta-field}). Due to its high symmetry benzene yields the same spectra for the polarization in any direction in the plane of the molecule. Thus, we only carry out two calculations and weight the in-plane calculation double. The electrons are propagated with a time step of \SI{0.05}{\au} and a first order Crank-Nicolson propagator\cite{ullrichTimedependentDensityfunctional2016} with a one-step predictor--corrector scheme for \SI{3500}{\au}. The nuclei use the same time step. The MTEF results were obtained with 100 and 150 trajectories at \SI{100}{\kelvin} and \SI{1000}{\kelvin}, respectively.

The benchmark of different QT parameters shown in \tab{gle} is done at \SI{100}{\kelvin} using a MACE\cite{mace} interatomic potential. The potential was trained on 500 structures from ab initio quantum thermostat molecular dynamics at the same temperature and with the same DFT settings. The QT dynamics was run with a time step of \SI{0.5}{\femto\second} for \SI{125}{\pico\second}. The PIMD distributions were sampled with 64 beads for \SI{100}{\pico\second} at the same time step.

\begin{table}[h]
    \centering
    \begin{tabular}{c|c|c|c|c}
        Name & $N_s$& $\hbar \omega / kT$ & Additional information & $\omega_\text{max}$ \\
        \hline
        QT 1 & 6 & 50 & strong coupling & \SI{3475.18}{\per\centi\metre} \\
        QT 2 & 6 & 100 & strong coupling & \SI{6950.36}{\per\centi\metre} \\
        QT 3 & 8 & 100 & $K(\omega) \sim 0.01 \omega_\text{max}$ & \SI{6950.36}{\per\centi\metre} \\
        QT 4 & 8 & 100 & $K(\omega) \sim 0.1 \omega_\text{max}$ & \SI{6950.36}{\per\centi\metre} \\
        \hline
    \end{tabular}
    \caption{The pre-fitted GLE parameter sets\cite{gle4md} available for benzene at \SI{100}{\kelvin}. The largest normal mode frequency of benzene is approximately \SI{3200}{\per\centi\metre}.}
    \label{tab:gle}
\end{table}

The initial conditions for the MTEF were generated with the exact DFT forces. For the QT sampling the parameter sets labelled with $N_s = 8$, $K(\omega) \sim 0.1 \omega_\text{max}$ (i.e. QT 4) with $\hbar \omega/kT = 100$ for \SI{100}{\kelvin} and $\hbar \omega/kT = 20$ for \SI{1000}{\kelvin} were used. The positions and momenta were picked every \SI{500}{\femto\second}.

\subsection{Results
\label{sec:benzene-results}}
\begin{figure}[h]
	\includegraphics{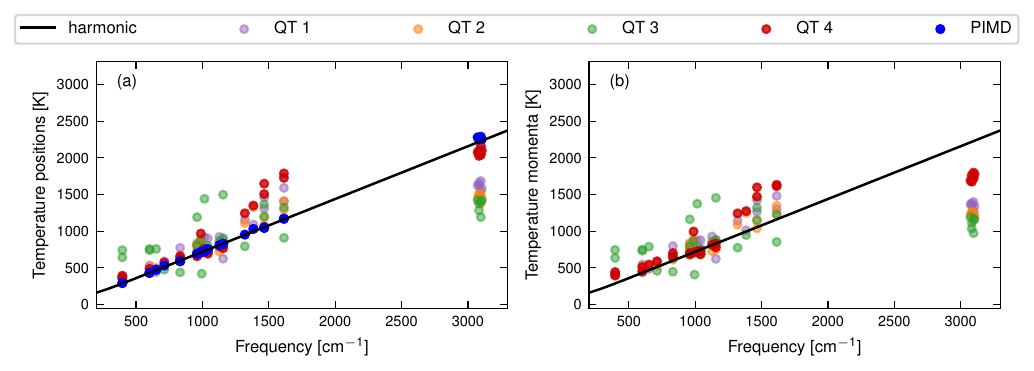}
	\caption{Effective temperatures obtained from the positions (a) and momenta (b) of quantum thermostat trajectories of benzene with different parametrizations (see \tab{gle}). This is compared to temperatures from a PIMD simulation (blue) for the positions and to quantum harmonic vibrational temperatures [black line, \eqn{Teff}] for positions and momenta.%
	\label{fig:benzene_Teff}}
\end{figure}

To understand how well the quantum thermostat approximates the distributions of positions and momenta we compare the different parametrizations listed in \tab{gle}. The effective temperature of each normal mode position and momentum is shown in \Fig{benzene_Teff}. The harmonic reference corresponds to \eqn{Teff}. The temperatures directly relate to the variance of the sampled distribution projected onto each normal mode position or momentum: $T_\text{eff} = \text{var}(X) \omega /k_B$, in the case of dimensionless normal modes we use here (see Appendix~\ref{app:thermal-wigner} for the normal modes definition). The PIMD results match the quantum harmonic temperatures very closely, indicating that benzene is, as expected, a very harmonic molecule. All quantum thermostat distributions underestimate the vibrational temperatures for the frequencies above \SI{3000}{\per\centi\metre}, which correspond to the \ce{C-H} stretching modes. Moreover, the mid-range frequencies around \SI{1500}{\per\centi\metre} are too high in temperature. This is due to zero-point energy (ZPE) leakage, which is a common problem for semiclassical methods such as the quantum thermostat\cite{huppertSimulationNuclear2022a}. Due to anharmonic coupling between normal modes, high-temperature modes leak energy to modes of lower energy. The parameter set QT 4 is able to keep the high-temperature modes at higher temperatures than any other parametrization, both for positions and momenta.

Different internal coordinate distributions show that the quantum thermostat (parametrization QT 4) reproduces PIMD distributions very well. The slight underestimation of the width of the \ce{C-H} bond length distribution and the overestimation of the \ce{C-C} distribution by QT sampling is another sign of ZPE leakage. Classical sampling, on the other hand, completely fails to capture the correct distributions at \SI{100}{\kelvin}.

The slight anharmonic shift in the distance of opposite carbon atoms (C1--C4) and, to a lesser extent, the bonded carbon-carbon distance is due to contributions from the breathing mode of benzene. A cubic term in the potential of such a totally symmetric mode is allowed by symmetry, while for other one-dimensional irreducible representations it is not\cite{molecular_symmetry}. The cubic term skews the distribution towards greater bond lengths, where the potential is lower than expected from the harmonic approximation. In principle, the same applies to the totally symmetric \ce{C-H} stretch, but we do not observe a clear anharmonic behaviour in that case. Overall, the position distribution of benzene is little impacted by anharmonic effects.

The momentum distributions are impacted even less, as anharmonic effects only enter the momentum distributions indirectly in quantum sampling, due to the fact that positions and momenta do not commute. Comparing the quantum thermostat to the harmonic reference, plotted in \fig{benzene_Teff}(b), is thus sufficient to assess its accuracy.

\begin{figure}[h]
	\includegraphics{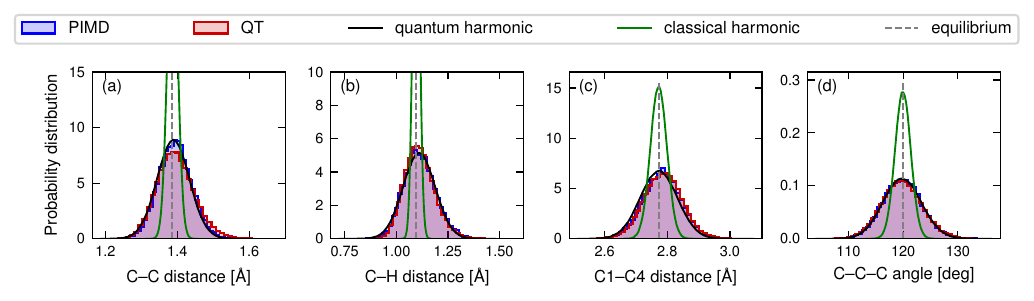}
	\caption{Distributions of internal coordinates of benzene at \SI{100}{\kelvin}. The quantum thermostat distribution is simulated with the chosen parametrization QT 4. All distributions are calculated averaged over all six equivalent distances or angles in benzene. The C1--C4 distance in (c) refers to the distance of opposite carbon atoms in the benzene ring. %
	\label{fig:benzene_dist}}
\end{figure}

\begin{figure}[h]
	\includegraphics{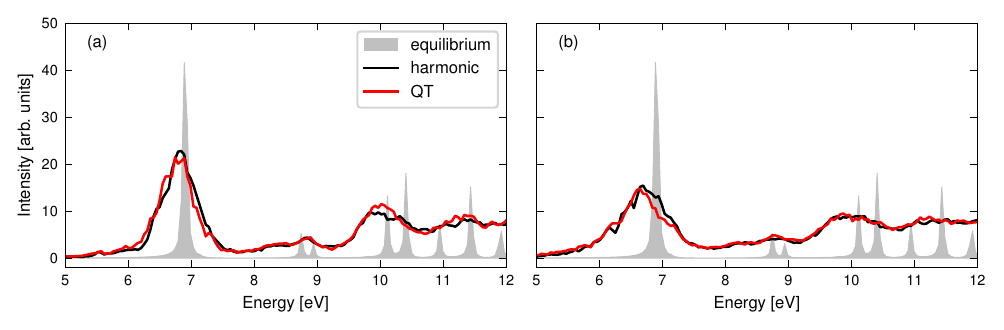}
	\caption{Photoabsorption spectra of benzene at different temperatures of (a) \SI{100}{\kelvin} and (b) \SI{1000}{\kelvin}. %
	\label{fig:benzene_spectra}}
\end{figure}

Having sampled the initial nuclear distribution, we proceed to calculate the vibronic spectrum of benzene, which has previously been measured experimentally\cite{exp_benzene} and simulated with RT-TDDFT\cite{vibronic_spectra, lopataModelingFast2011}. Applying an electric kick at time zero allows us to compute the spectra (\fig{benzene_spectra}) from the average dipole moment according to \eqs{linear-spec}{dipole-av}. Since photoionization occurs at high energies, which are not well described in FHI-aims, the spectra are only shown up to \SI{12}{\electronvolt}.

The single-trajectory spectrum is initialized at equilibrium, with the nuclei remaining stationary throughout the nonadiabatic dynamics trajectory. Therefore, this spectrum in \fig{benzene_spectra} reflects pure electronic excitations and no dependence on temperature. Multitrajectory Ehrenfest dynamics gives a more realistic description by accounting for nuclear dynamics and nuclear quantum effects. The MTEF spectra are significantly broadened compared to STEF. This agrees well with experimental absorption spectra\cite{exp_benzene} as well as MTEF spectra calculated in \refx{vibronic_spectra}. Increasing the temperature to \SI{1000}{\kelvin} further enhances this effect, and also shifts the first peak to lower energies. As expected based on the small extent to which anharmonicity influenced nuclear distributions in our benchmarking study, there is little difference between spectra calculated from quantum harmonic versus quantum thermostat initial conditions.

\clearpage
\section{Water dimer}
\subsection{Quantum thermostat parametrization for the water dimer}\label{sec:qt-vs-pimd}
\begin{figure*}[h]
\centering
\includegraphics{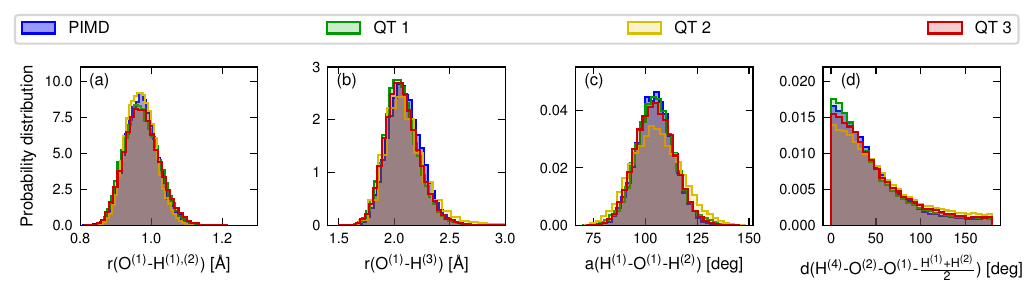}
\caption{Comparison of all three quantum thermostat parameter sets to the path integral molecular dynamics results for the water dimer at \SI{60}{\kelvin}. The nuclear labels refer to \fig{dimer_dist}.}
\label{fig:dimer-qt-pimd}
\end{figure*}

Of the parameter sets available from the GLE4MD website\cite{gle4md}, only three are suited for the water dimer at \SI{60}{\kelvin}. These are shown in \tab{gle-dimer}. In \fig{dimer-qt-pimd} we compare the distributions obtained using these three QT parametrizations against a reference PIMD simulation with 64 beads. The QT 2 parameters generally perform the worst, other than for the covalent bond lengths in \fig{dimer-qt-pimd}(a). The other two parameters do similarly well. We decided on the QT 3 parametrization, since this is the same one as we used for benzene.

\begin{table}[h]
    \centering
    \begin{tabular}{c|c|c|c|c}
        Name & $N_s$& $\hbar \omega / kT$ & Additional information & $\omega_\text{max}$ \\
        \hline
        QT 1 & 6 & 100 & strong coupling & \SI{4170.21}{\per\centi\metre} \\
        QT 2 & 8 & 100 & $K(\omega) \sim 0.01 \omega_\text{max}$ & \SI{4170.21}{\per\centi\metre} \\
        QT 3 & 8 & 100 & $K(\omega) \sim 0.1 \omega_\text{max}$ & \SI{4170.21}{\per\centi\metre} \\
        \hline
    \end{tabular}
    \caption{The pre-fitted GLE parameter sets\cite{gle4md} available for the water dimer at \SI{60}{\kelvin}.}
    \label{tab:gle-dimer}
\end{table}

\subsection{O--H bond lengths and the HOMO--LUMO gap}

\begin{figure}[h!]
    \centering
    \includegraphics{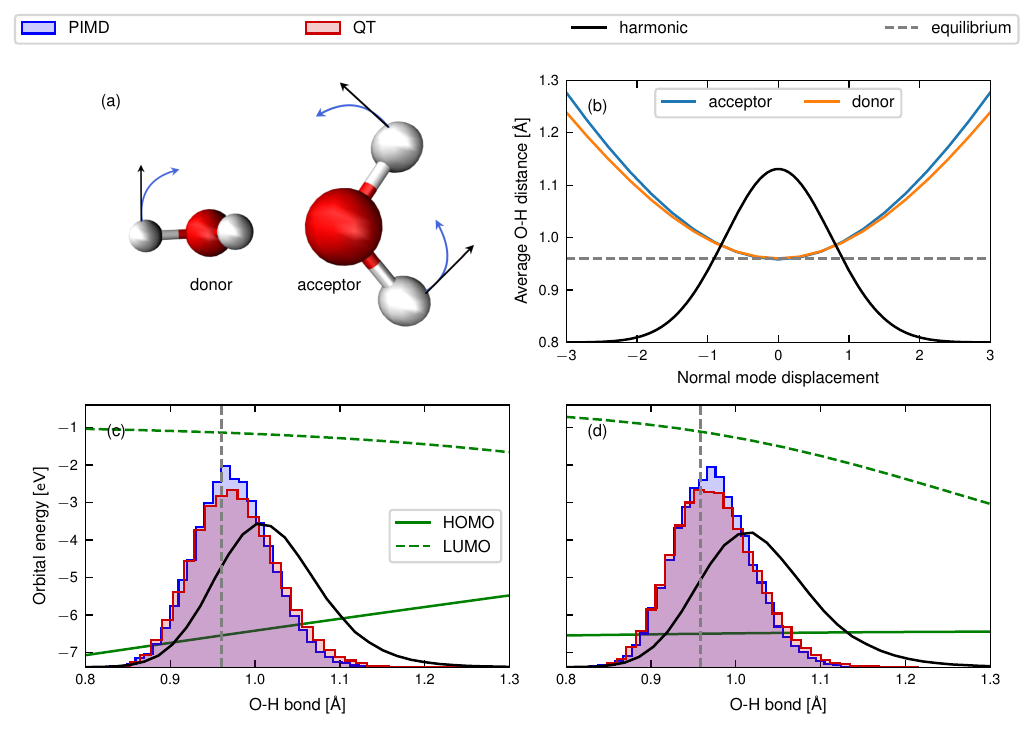}
    \caption{The lowest frequency normal mode of the water dimer is shown schematically in (a). The black arrows are the actual movement of the atoms in the normal mode. The blue arrows show the actual rotation that is being approximated. The harmonic distribution of this normal mode and the \ce{O-H} bond lengths (averaged over the two bonds for each molecule) of geometries displaced only along this normal mode are plotted in (b). In (c) and (d) are the sampled O--H bond lengths for the donor and acceptor molecule, respectively, from PIMD, QT and harmonic sampling. Additionally, the HOMO and LUMO energies are shown from modified equilibrium geometries, obtained by symmetrically scaling the two O--H bonds in the donor and acceptor molecule, respectively. The y-axis of the sampled probability distributions are not shown in (b) to (c). }
    \label{fig:dimer-HOMO-LUMO}
\end{figure}

Harmonic sampling of the water dimer leads to enlarged \ce{O-H} bond lengths (\fig{dimer-HOMO-LUMO}(c) and (d)). This happens due to low frequency normal modes; the lowest one is shown in \fig{dimer-HOMO-LUMO}(a). The linear motion of the normal modes (black arrows) leads to increased bond lengths upon displacement along the normal mode. This is shown as well in \fig{dimer-HOMO-LUMO}(b). A true rotation (blue arrows in \fig{dimer-HOMO-LUMO}(a)) conserves the bond lengths, however the normal modes are by construction linear and thus cannot capture this rotation accurately.

\Fig{dimer-HOMO-LUMO} additionally shows that the HOMO--LUMO gap decreases in both the donor (c) and acceptor (d) molecules for larger \ce{O-H} bond lengths. The low energy intensity of the spectrum \fig{dimer_spectra} is dominated by HOMO--LUMO transitions. Thus the enlarged \ce{O-H} bond lengths from harmonic sampling give rise to the increased intensity seen at low energies in the harmonic spectrum.

\clearpage
\section{Phenanthrene/water dimer complex: Excited states dynamics}

\subsection{Transition dipole moments for charge transfer}\label{sec:transition-dipole}
A very simple, but inaccurate picture of electronic excitation upon applying a delta-like electric field comes from considering the ground state MOs of the system. An excitation can be represented from the ground state by taking an electron out of an occupied orbital $\phi_i$ and putting it into an unoccupied orbital $\phi_j$. The energy of the excitation $E_{ij}$ is the difference between the energies of the two orbitals $i$ and $j$. The intensity is proportional to $E_{ij} \cdot |\bra{\phi_i} \boldsymbol{r} \ket{\phi_j}|^2$.

We present here the excitation energies $E_{ij}$ and transition dipole moments $\bra{\phi_i} \boldsymbol{r} \ket{\phi_j}$ between the occupied phenanthrene orbitals $i$ and unoccupied water orbital $j$ relevant for the charge transfer. The transition dipole moments are computed for all three spatial directions, where $z$ corresponds to the direction perpendicular to phenanthrene, $y$ to its symmetry axis (in equilibrium) and $x$ to the last orthogonal direction. The analysis is done for the initial nuclear geometries of the two trajectories studied in more detail in Section~\ref{sec:dimer-phen} in the main text.

\begin{table}[h]
    \centering
    \begin{tabular}{c|c|c|c|c|c|c}
        trajectory & direction $\boldsymbol{r}$ & occupied orbital $i$ & unoccupied orbital $j$  & $E_{ij}$ [\si{\electronvolt}] & $\bra{\phi_i} \boldsymbol{r} \ket{\phi_j}$ & $E_{ij} \cdot |\bra{\phi_i} \boldsymbol{r} \ket{\phi_j}|^2$ \\
        \hline
        T1 & $x$ & HOMO & LUMO$+3$ & 4.75 & $-0.046$ & 0.010 \\
        T1 & $y$ & HOMO & LUMO$+3$ & 4.75 & $0.178$ & 0.150 \\
        T1 & $z$ & HOMO & LUMO$+3$ & 4.75 & $0.027$ & 0.003 \\
        T1 & $x$ & HOMO$-1$ & LUMO$+3$ & 4.90 & $-0.280$ & 0.384 \\
        T1 & $y$ & HOMO$-1$ & LUMO$+3$ & 4.90 & $-0.305$ & 0.456 \\
        T1 & $z$ & HOMO$-1$ & LUMO$+3$ & 4.90 & $-0.170$ & 0.141 \\
        \hline
        T2 & $x$ & HOMO & LUMO$+3$ & 4.68 & $-0.500$ & 1.170 \\
        T2 & $y$ & HOMO & LUMO$+3$ & 4.68 & $0.154$ & 0.111 \\
        T2 & $z$ & HOMO & LUMO$+3$ & 4.68 & $0.113$ & 0.060 \\
        T2 & $x$ & HOMO$-1$ & LUMO$+3$ & 4.80 & $0.096$ & 0.044 \\
        T2 & $y$ & HOMO$-1$ & LUMO$+3$ & 4.80 & $-0.262$ & 0.329 \\
        T2 & $z$ & HOMO$-1$ & LUMO$+3$ & 4.80 & $0.099$ & 0.047 \\
        \hline
    \end{tabular}
    \caption{Excitation energies $E_{ij}$ and transition dipole moments $\bra{\phi_i} \boldsymbol{r} \ket{\phi_j}$ for initial geometries of two different trajectories.}
    \label{tab:trans-dipole}
\end{table}

\subsection{Charges of all trajectories}
\begin{figure*}[h]
	\includegraphics{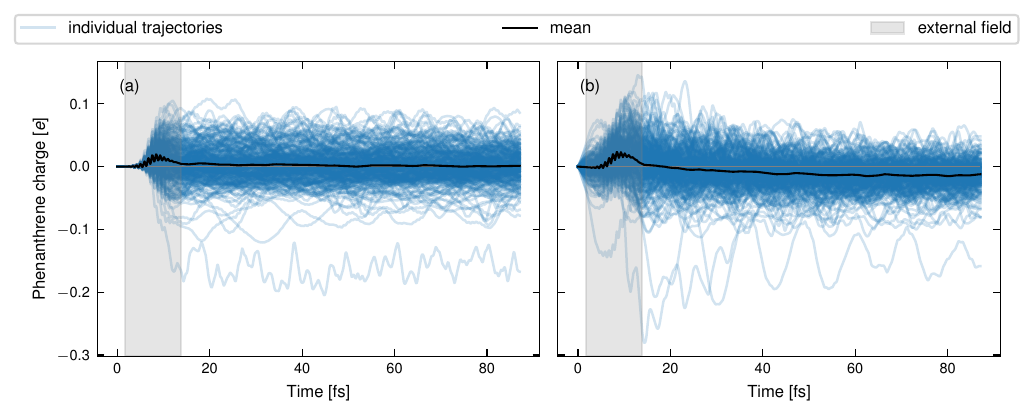}
	\caption{The Mulliken charge of phenanthrene is shown with (a) clamped nuclei and (b) moving nuclei. In light blue are the charges of all 255 trajectories; the averaged charges are shown as well in black. The charge at time zero was subtracted from each trajectory. %
	\label{fig:all-charges}}
\end{figure*}
\Fig{all-charges} shows the phenanthrene charges of each individual trajectory, some of which can deviate substantially from the mean. The electric field leads to a depletion of electronic density on phenanthrene. Without nuclear motion the positive charge on phenanthrene stays near-constant. The Ehrenfest trajectory with the same initial nuclear geometry displays a reversal of the charge transfer resulting in a negative phenanthrene charge in the end.

\subsection{Full analysis of five trajectories}\label{sec:MO-analysis}
\begin{figure*}[h]
	\includegraphics{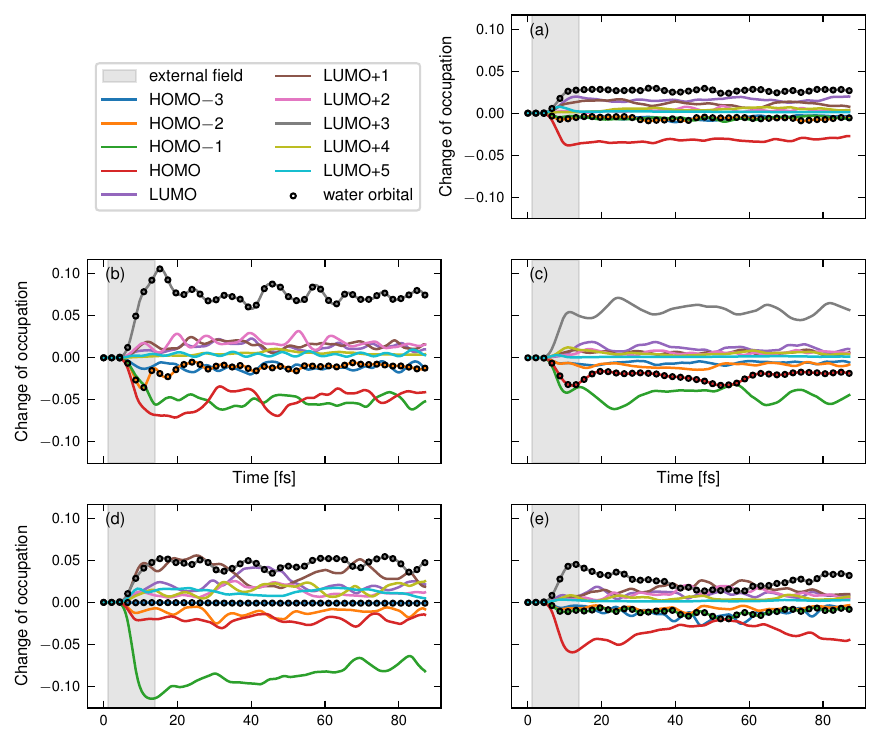}
	\caption{The change of MO occupations with clamped nuclei for all five trajectories T1-T5.   %
	\label{fig:clamped-occupation}}
\end{figure*}

\begin{figure*}[h]
	\includegraphics{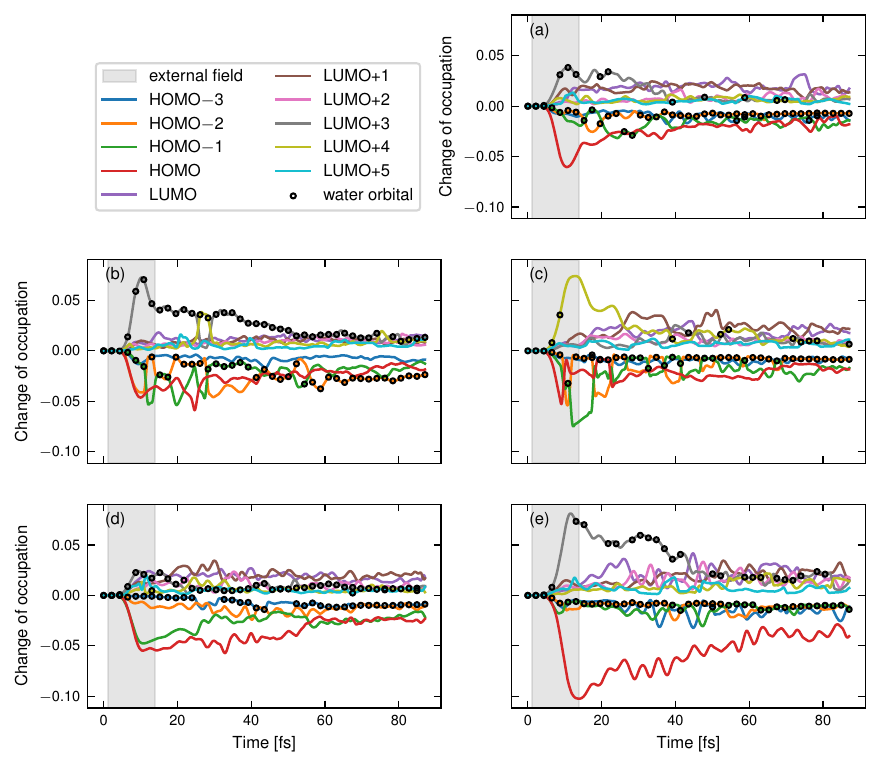}
	\caption{The change of MO occupations with moving nuclei for all five trajectories T1-T5.   %
	\label{fig:EF-occupation-evolution}}
\end{figure*}

\Fig{clamped-occupation} shows that without nuclear motion the populations of the MOs do not significantly change after application of the external field. The small changes that occur point towards a coupling between the MOs beyond what is described by nonadiabatic couplings in \eqn{occupation-evolution}. This comes from the fact that this is an approximation as discussed in Sec. \ref{sec:nonadiabatic-derivation}. The populations of all orbitals in a range of HOMO$-3$ to LUMO$+5$ with nuclear dynamics is shown in \fig{EF-occupation-evolution}.

\begin{figure*}[h]
	\includegraphics{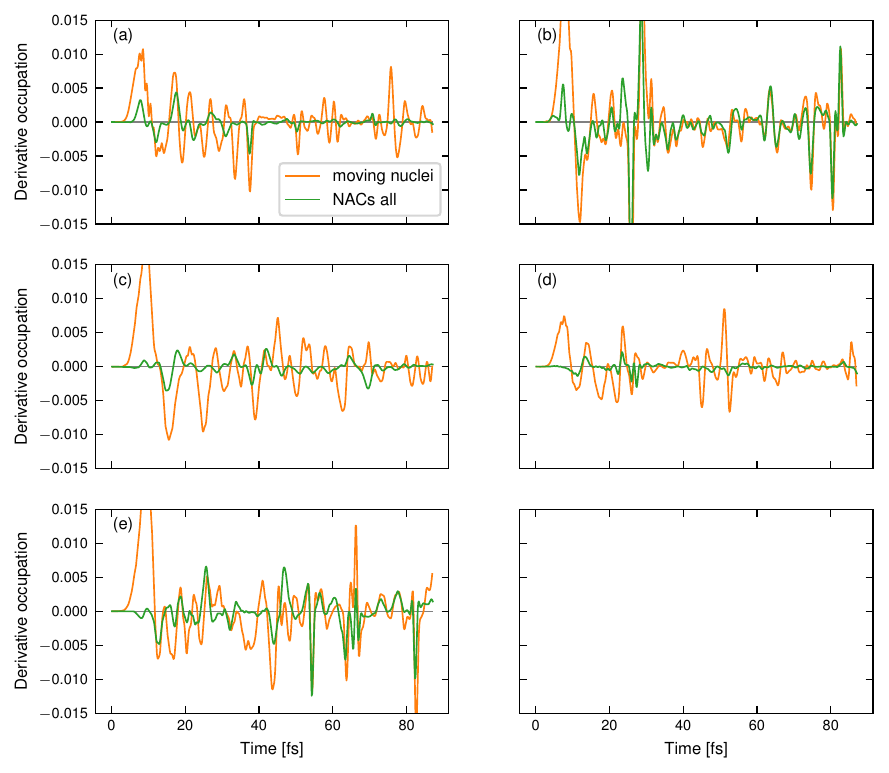}
	\caption{The derivative of the occupation of the water orbital (in the case of moving nuclei) is shown for all five trajectories T1-T5. In orange is the numerical derivative of the occupations and in green the one approximated using the NACs. The MO whose population derivative is shown is LUMO$+3$, except in panel (c) it is LUMO$+4$, which has a larger contribution from water. %
	\label{fig:MO-derivative}}
\end{figure*}

\Eq{occupation-evolution} allows us to express the temporal derivative of a MO occupation. This is shown for all five trajectories in \fig{MO-derivative} (green) and compared to numerical derivatives (orange) of the occupation of the excited water MO in \fig{MO-derivative}. Only water NACs were taken into account in the derivatives.

\begin{figure*}[h]
	\includegraphics{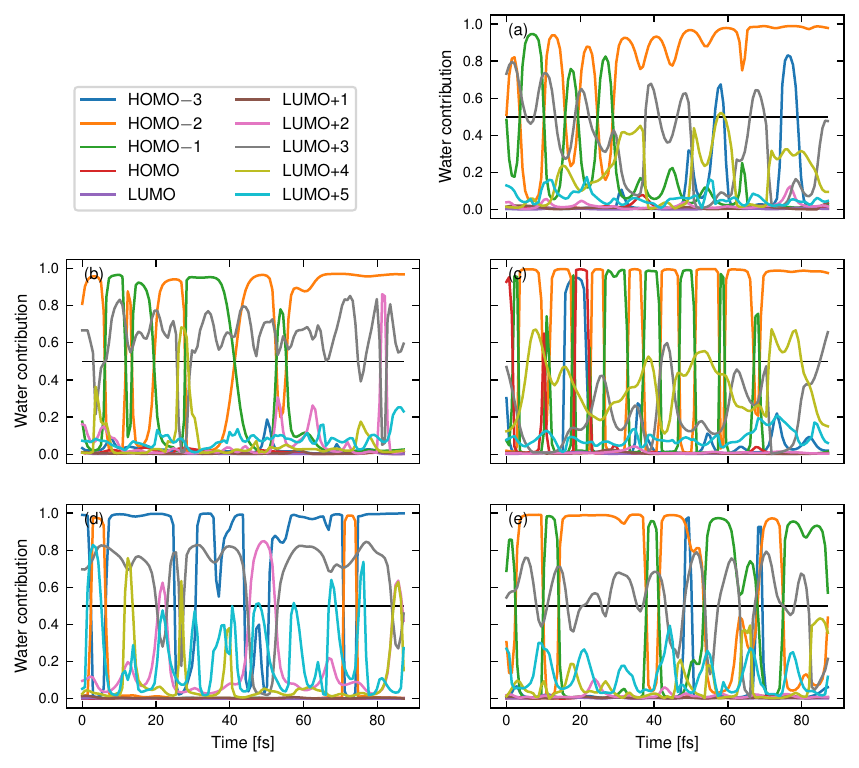}
	\caption{The water contribution of all orbitals in the range of HOMO$-$3 to LUMO$+$5 based on a Mulliken charge analysis is shown.    %
	\label{fig:water-contr-all}}
\end{figure*}

\Fig{water-contr-all} displays the degree of localization of each MO on water. In the range of MOs shown there is typically one virtual orbital on water, either LUMO$+$3 or LUMO$+$4. Adiabatic charge transfer is recognizable at the beginning of the trajectories for panel (a) on LUMO$+3$ (see discussion in the main text) and panel (c) on LUMO$+$4. In the other cases we see no sign of adiabatic charge transfer on virtual MOs. One of the displayed occupied MOs is usually on water as well. Here, however, we do not see signs of adiabatic charge transfer.

\begin{figure*}[h]
	\includegraphics{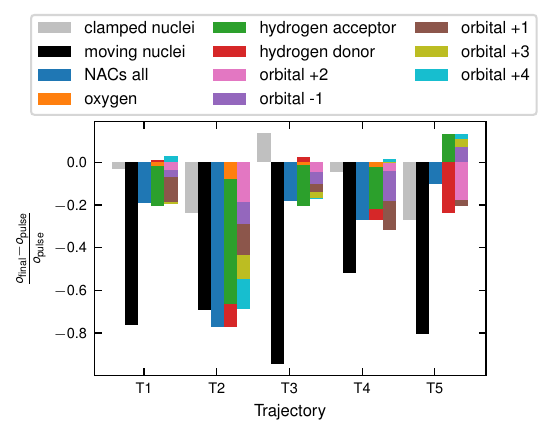}
	\caption{Difference of the population of the water orbital starting from the end of the pulse $o_\text{pulse}$ to the end of the simulation $o_\text{final}$ is shown for all five trajectories. The MO whose population difference is shown is LUMO$+3$, except for T3 it is LUMO$+4$, which has a larger contribution from water. Clamped and moving nuclei use the occupations shown in \fig{clamped-occupation} and \fig{EF-occupation-evolution}, respectively. The other values integrate the time derivative of the occupations obtained with NACs, as shown in \fig{MO-derivative} for all NACs. This is also shown split up into different contributions from nuclei and orbitals.%
	\label{fig:NACs-integrated}}
\end{figure*}

\Fig{NACs-integrated} displays the population differences of the virtual MO initially on water. With clamped nuclei (grey) there is no large change, while nuclear dynamics (black) leads to a significant decrease in its population. The contribution calculated with NACs is also split up into different nuclei groups and orbitals around the MO of interest. The agreement of the result with nonadiabatic couplings to the value obtained directly from the populations of the Ehrenfest trajectories T1 and T3 is poor. However, the MO here undergoes adiabatic charge transfer from water to phenanthrene (see \fig{water-contr-all}(a) and (c)) and we therefore do not expect a good description with water NACs alone. Trajectory T5 shows poor agreement as well, which may in part be explained by the fact that LUMO$+$3 has only slightly over 0.5 water contribution (see \fig{water-contr-all}(e)) on average. In the cases T2 and T4 where the NACs match the moving nuclei results better LUMO$+$3 always has a water contribution above 0.5 (other than during state switching with LUMO$+$2 or LUMO$+$4). The hydrogen motion in the acceptor water molecule is responsible for the majority of the change in population.

\clearpage
\section{Propagation with nonadiabatic couplings%
\label{sec:nonadiabatic-derivation}}
We show here derivations of \eqs{nonadiabatic-evolution}{occupation-evolution}. These are used to express the time-derivative of the MO population with nonadiabatic couplings. This is an approximation, which is also further discussed here.

The RT-TDDFT orbitals $\psi_\alpha(\bm{r}, t)$ can be written in the basis of ground state DFT orbitals $\phi_i(\bm{r})$ with the coefficients $c_{i\alpha}(t) = \bra{\phi_i}\ket{\psi_\alpha}$
\begin{equation} \label{eq:td-orbitals}
    \psi_\alpha(\bm{r}, t) = \sum_i c_{i\alpha}(t) \phi_i(\bm{r}).
\end{equation}
The orbitals $\psi_\alpha$ are propagated with a time-dependent Schrödinger equation
\begin{equation}
    \label{eq:TDKSE2}
    \iu \hbar \frac{\partial}{\partial t} \psi_\alpha(\boldsymbol{r}, t) = \hat{H}^\text{KS} [\rho] (\boldsymbol{R}, t) \, \psi_\alpha (\boldsymbol{r}, t)
\end{equation}
where the time-dependent Hamiltonian $\hat{H}^\text{KS}$ in \eqn{KS-hamiltonian} is evaluated at the density constructed from the RT-TDDFT orbitals $\rho$ (see \eqn{KS-density}). The ground state orbitals fulfil a time-independent Schrödinger equation
\begin{equation} \label{eq:KS-DFT}
    \hat{H}_\text{gs}^\text{KS}[\rho_\text{gs}](\bm{R}) \phi_i(\bm{r}) = \varepsilon_i \phi_i(\bm{r}),
\end{equation}
where $\varepsilon_i$ are the orbital energies and
\begin{align} \label{eq:gs-KS}
    \rho_\text{gs}(\boldsymbol{r}) = \sum_{i=1}^{N_\text{occ}} |\phi_i(\boldsymbol{r})|^2.
\end{align}
The ground state Kohn--Sham Hamiltonian $\hat{H}_\text{gs}^\text{KS}$ is the same as the time-dependent Hamiltonian $\hat{H}^\text{KS}$ in \eqn{KS-hamiltonian} other than the external field term $v_\text{ext}(\boldsymbol{r}, t)$ that is missing. The Kohn--Sham Hamiltonians are functionals of the density, i.e. $\hat{H}_\text{gs}^\text{KS}$ is evaluated at the ground state density $\rho_\text{gs}(\bm{r})$, while $\hat{H}^\text{KS}$ is evaluated at the time-dependent density $\rho(\bm{r}, t)$.

We now insert \eqn{td-orbitals} into \eqn{TDKSE2}
\begin{equation}
    \sum_i \left\{ \iu \hbar \dv{c_{i\alpha}}{t} \phi_i(\bm{r}) + \iu \hbar c_{i\alpha} \dv{\phi_i(\bm{r})}{\bm{R}} \dv{\bm{R}}{t} \right\} = \sum_i c_{i\alpha} \hat{H}^\text{KS} [\rho] \phi_i(\bm{r})
\end{equation}
If we assume
\begin{equation}\label{eq:approx}
    \hat{H}^\text{KS}[\rho] \phi_i(\bm{r}) \approx \varepsilon_i \phi_i(\bm{r})
\end{equation}
and then multiply from the left with $\phi_j^*(\bm{r})$ and integrate over all electronic coordinates $\bm{r}$ we get
\begin{equation}
    \iu \hbar \dv{c_{j\alpha}}{t} + \iu \hbar \sum_i c_{i\alpha}(t) \bra{\phi_j} \frac{\partial}{\partial \bm{R}} \ket{\phi_i} \dv{\bm{R}}{t} = c_{j\alpha} \varepsilon_j
\end{equation}
This is equivalent to \eqn{nonadiabatic-evolution}.

To express the time-derivative of the population $o_i$ (in \eqn{occupation}) with nonadiabatic couplings we write
\begin{multline} \label{eq:occupation-evolution2}
    \dv{o_i}{t} = \sum_\alpha \dv{c_{i\alpha}}{t} c_{i\alpha}^* + c.c. = 2 \ \text{Re} \left[ \sum_\alpha \dv{c_{i\alpha}}{t} c_{i\alpha}^* \right] = \\
    2 \ \text{Re} \left[ \sum_\alpha \left\{ - \frac{\iu}{\hbar} \varepsilon_i c_{i\alpha} c_{i\alpha}^* - \sum_m \dot{R}_m \sum_j d_{ij}^m c_{j\alpha} c_{i\alpha}^* \right\} \right] = 2 \ \text{Re} \left[ - \sum_\alpha \sum_m \dot{R}_m \sum_j d_{ij}^m c_{j\alpha} c_{i \alpha}^*\right].
\end{multline}

The approximation is introduced by \eqn{approx}. Comparing it to \eqn{KS-DFT}, which is exact, we see that without external field $v_\text{ext}(\boldsymbol{r}, t) = 0$ the two Hamiltonians are the same. Moreover, when the electrons are in the ground state $\rho(\bm{r}, t) = \rho_\text{gs}(\bm{r})$ the Hamiltonians are also evaluated on the same density. Hence, we can expect that the evolution of the populations is well described by \eqn{occupation-evolution2} when the external field has mostly vanished and the electronic density is close to the ground state one.

\clearpage
\bibliography{references.bib}